\documentclass[preprint,comments,norevision]{ptephy_om}
\preprintnumber{RIKEN-iTHEMS-Report-26, KYUSHU-HET-394}
\revisionnum{1}

\usepackage{booktabs}

\usepackage{hyperref}
\usepackage{orcidlink}

\newtheorem{theorem}{Theorem}[section]
\newtheorem{proposition}[theorem]{Proposition}
\theoremstyle{remark}

\newcommand{\Zhyb}{\vsub{Z}{hyb}}
\newcommand{\ZB}{\vsub{Z}{B}}
\newcommand{\PhiB}{\vsub{\Phi}{B}}
\newcommand{\Wref}{\vsub{W}{ref}}
\newcommand{\Phiref}{\vsub{\Phi}{ref}}
\newcommand{\Reff}{\vsub{R}{eff}}
\newcommand{\Scounter}{\vsub{S}{ct}}
\DeclareMathOperator{\Arf}{Arf}
\DeclareMathOperator{\erfc}{erfc}
\DeclareMathOperator{\median}{median}
\newcommand{\cZ}{\mathcal{Z}}
\newcommand{\cN}{\mathcal{N}}

\title{\boldmath Exact bosonized phases as a benchmark for the lattice $\eta$ invariant
in two dimensions}

\author{Okuto Morikawa \orcidlink{0000-0002-0044-4491}}
\affil{Center for Interdisciplinary Theoretical and Mathematical Sciences (iTHEMS),
RIKEN, Wako 351-0198, Japan
\email{okuto.morikawa@riken.jp}
}

\author[2]{Soma Onoda \orcidlink{0009-0008-9886-9279}}
\affil[2]{Department of Physics, Kyushu University, 744 Motooka, Nishi-ku,
Fukuoka 819-0395, Japan}

\begin{document}
\begin{abstract}
In anomaly-inflow formulations of lattice chiral gauge theories, the phase of
the fermion weight is a lattice counterpart of the $\eta$ invariant; its
behavior on rough gauge fields, however, has not been understood so far. In
this paper, we show that for two-dimensional $U(1)$ chiral gauge theories the
bosonized lattice theory evaluates this phase exactly and robustly, and we
clarify which part of the weight is fixed at finite lattice spacing and which
part is left to the continuum limit. For the 3-4-5-0 model on a torus with
vanishing flux, the phase of the Villain-type bosonic partition function at
the free-fermion radius, with the spin structure supplied by an Arf sign,
coincides with that of the
continuum Weyl determinant at any lattice spacing without counterterms, for
every gauge field with no plaquette at $-1$; this is nothing but the phase of
continuum fermions on the interpolated lattice field. This radius, like the
spin structure, must be imposed at finite lattice spacing.
The modulus from lattice fermions is left to the continuum limit; the hybrid
weight is discontinuous at finite spacing, because zeros of the modulus are
displaced from vortices of the phase, but converges uniformly whenever the
modulus does. Then, using this benchmark, we examine the boundary-fermion
determinant of Yonekura. Away from its zeros, the phase converges as $a^2$
without counterterms on smooth backgrounds. On Gaussian ensembles of rough
fields, the median phase deviation induced by the transverse field is about
$0.025\,(q_{\max}ea)^2$ for weak fields; the phase, however, depends on the
bulk extension once plaquette angles of the largest charge exceed $\pi$, and
no operator that sees only the charge-$q$ links can resolve such fields. We
hope that this benchmark will be useful to test lattice $\eta$ invariants in
four dimensions.
\end{abstract}
\subjectindex{B31, B34, B38}
\maketitle

\tableofcontents

\section{Introduction}
\label{sec:intro}
In the anomaly-inflow construction of chiral gauge theories, the difficult
part is the phase of the fermion weight: a chiral fermion in $d$ dimensions
can be realized as the boundary mode of a massive fermion in $d+1$
dimensions, and for an anomaly-free matter content the resulting partition
function is independent of the bulk; its modulus is that of the $d$-dimensional determinant, and its
phase is governed by the $\eta$ invariant of the bulk Dirac
operator~\cite{Kaplan:1992bt,Shamir:1993zy,Witten:2019bou}. Recently,
Yonekura~\cite{Yonekura:2026sec} reformulated this construction with a local
boundary condition in terms of second-order operators; the partition function
is the ratio $\det K_m/\det K_M$ of the determinants of a physical operator
with mass $m$ and of a positive regulator operator with mass $M$. On the
lattice, the operator is, in the bulk, $M-m$ times a Wilson Dirac operator
plus a curvature term; for unit Wilson parameter and a particular
discretization of the boundary condition, it reduces, up to that term, to the
boundary-fermion construction of Shamir~\cite{Shamir:1993zy}. Power counting
indicates that the phase of the lattice partition function needs no
counterterm~\cite{Yonekura:2026sec}. However, as in earlier lattice
implementations of the $\eta$ invariant~\cite{Aoyama:1999hg,Kikukawa:2001mw},
whether this phase converges to the continuum one for the gauge fields that
matter in the functional integral has not been tested so far;
Ref.~\cite{Yonekura:2026sec} leaves the numerical evaluation to future work
and expects the smoothness (admissibility) of the gauge field on the boundary
and in the bulk to be important.

More recently, a related line of work keeps the fermions in the continuum.
Craig~\cite{Craig:2026gim} constructed a gauge-invariant measure for overlap
fermions in non-Abelian chiral gauge theories, and Hsu and
Witten~\cite{Hsu:2026sm,Witten:2026note} proposed to couple continuum Weyl
fermions to a gauge field interpolated from the lattice links, with the phase
fixed by the $\eta$ invariant. On smooth weak-field backgrounds, the overlap
and continuum Weyl determinants agree up to local
counterterms~\cite{Hsu:2026sm}; for one generation of $SU(5)$ on a
four-torus, the two weights were proved to agree in the continuum limit along
smooth paths of gauge fields with a uniform Dirac gap, up to a normalization
and a local Yang--Mills counterterm~\cite{Liu:2026mat}. Numerical tests of the
$\eta$-invariant phase against independently known results were reported for
the 3-4-5-0 model~\cite{Misumi:2026num} and, with gauge fields independent of
one coordinate, for an anomaly-free $SU(5)$ theory in four
dimensions~\cite{Misumi:2026aps}. Both use continuum fermions and the
Atiyah--Patodi--Singer $\eta$ invariant; the former takes, as we do below, the
exact torus determinant on flat connections as the reference. It was also
shown that the overlap Weyl fermion is not reflection positive at finite
lattice spacing~\cite{Lu:2026rp}. In these works, however, two questions are
not addressed: the phase of a lattice operator in $d+1$ dimensions on rough
gauge fields, for which an exact reference is needed (Sect.~\ref{sec:eta}),
and the compatibility of a phase and a modulus of different origin
(Sect.~\ref{sec:mod}).

In two dimensions, there is another route to anomaly-free chiral gauge
theories on the lattice: through Abelian
bosonization~\cite{Coleman:1974bu,Mandelstam:1975hb}, the gauge anomaly
becomes a mixed 't~Hooft anomaly of a compact boson. Lattice formulations in
which gauge invariance is exact for anomaly-free charge assignments have been
constructed in the Euclidean
formalism~\cite{DeMarco:2023hoh,Berkowitz:2023pnz,Morikawa:2024zyd} and, with
exactly solvable Hamiltonians for the 3-4-5-0 model, in the Hamiltonian
formalism~\cite{Seifnashri:2026es,Thorngren:2026sd}. In a Hamiltonian
formulation with $\bbZ_N$ gauge fields, in which the compact bosons are
replaced by finite-dimensional clock variables, the 3-4-5-0 model was
simulated by tensor-network methods, and its infrared at $N=6$ was found to
be a compact boson slightly off the free-fermion
radius~\cite{Lootens:2026kcg}. Note that the Euclidean
constructions describe the bosonic theory, in which the spin structures of the
fermions are summed over; Ref.~\cite{Berkowitz:2023pnz} considers the variant
of the 3-4-5-0 model with gauged fermion parity in order to avoid the Arf
invariant, and Ref.~\cite{DeMarco:2023hoh} leaves the introduction of a spin
structure as an extension. In Ref.~\cite{Seifnashri:2026es}, the fermionic
theory is obtained from the bosonic one by a fermionic gauging of a $\bbZ_2$
symmetry, and fermionic lattice Hamiltonians with exact chiral symmetries,
from which lattice chiral gauge theories follow by gauging, were given in
Refs.~\cite{Lu:2026fv,Dharanikota:2026nos}. An extension of the bosonized
construction to non-Abelian gauge groups was proposed in
Ref.~\cite{Onoda:2026nab}.\footnote{Recently, the spectrum of the 3-4-5-0 model on a circle was computed in a
gauge-fixed Hamiltonian formulation with continuum fermions by Hamiltonian
truncation and was found to agree with the bosonized
solution~\cite{Cohen:2026foz}; there, as for the phase in the present paper,
bosonization serves as an exact reference.}

These observations give rise to a question: can the bosonized lattice theory
supply the phase of the chiral fermion weight? Let $\ZB[U;s]$ be the
partition function of the bosonized lattice theory in a gauge field $U$ for a
spin structure $s$, and
\begin{equation}
 \PhiB[U;s]\equiv\frac{\ZB[U;s]}{|\ZB[U;s]|}
\label{eq:PhiB}
\end{equation}
its phase. Note that $\PhiB$ is the phase of the partition function
\textit{after} the bosons are integrated, not the imaginary part of the bosonic
action. The proposal that we examine in this paper is to use $\PhiB$ as the
phase of the chiral fermion weight, that is, as an evaluation of the quantity
that a lattice $\eta$ invariant is meant to supply. It is gauge invariant for
anomaly-free charges by construction, and it needs no extension of the gauge
field to three dimensions. In its simplest use, the phase is combined with
the modulus $A_a[U]\ge0$ of a lattice fermion determinant at lattice spacing
$a$ into the \textit{hybrid} weight
\begin{equation}
 \Zhyb[U;s]\equiv A_a[U]\,\PhiB[U;s],
\label{eq:hyb}
\end{equation}
so that the convergence of a lattice $\eta$ invariant is never needed.

Then, two questions decide what such a prescription achieves. Let
$\Wref[A;s]$ be the continuum weight of the target fermions and
$\Phiref\equiv\Wref/|\Wref|$. The questions are as follows:
\begin{description}
\item[(A) Phase equivalence.]\hspace{0.5em}Is there a local counterterm $\Scounter$ such
that
\begin{equation}
 \frac{\PhiB[U;s]}{\Phiref[A(U);s]}
 =\exp\bigl\{\rmi \Scounter[U;s]+\rmi\varepsilon_a[U;s]\bigr\},
 \qquad\varepsilon_a\xrightarrow{a\to0}0\;?
\label{eq:conjA}
\end{equation}
Note that the equality of anomalies does not imply this; two phases with the
same anomaly may differ by a gauge-invariant nonlocal functional.
\item[(B) Local completion.]\hspace{0.5em}Since $\Zhyb=\ZB\,\rme^{-\Delta\Gamma_a}$ with
\begin{equation}
 \Delta\Gamma_a[U;s]\equiv\ln\frac{|\ZB[U;s]|}{A_a[U]},
\label{eq:conjB}
\end{equation}
is $\Delta\Gamma_a$ a sum of local gauge-invariant counterterms and of terms
that vanish in the continuum limit? Taking the phase of a partition function
is not a local operation; thus, (B) does not follow from (A).
\end{description}
The words ``terms that vanish in the continuum limit'' in (B) admit three
readings, which turn out to have different answers:
\begin{description}
\item[(B1) Finite lattice spacing.]\hspace{0.5em}Up to local counterterms,
$\rme^{-\Delta\Gamma_a}$ is a continuous nonvanishing function of the link
variables, so that $\Zhyb$ is, like $\ZB$, a continuous weight.
\item[(B2) Uniform convergence.]\hspace{0.5em}$\Delta\Gamma_a$ is a local
counterterm plus a remainder whose supremum over the gauge fields of interest
vanishes as $a\to0$.
\item[(B3) Convergence of the weight.]\hspace{0.5em}After normalization,
$\Zhyb$ converges to $\Wref$ uniformly as $a\to0$.
\end{description}
(B2) implies (B3), but neither (B1) nor (B3) implies (B2).

\subsection{Summary of results}
\label{sec:summary}
In this paper, we determine, in the simplest nontrivial setting, which parts
of the answer are fixed at finite lattice spacing and which are left to the
continuum limit. We consider the 3-4-5-0 model~\cite{Wang:2013yta} on a
two-dimensional torus in the sector of vanishing flux, $Q=0$, with a fixed
spin structure. Our results are summarized in Table~\ref{tab:status}.
\begin{table}[t]
\centering
\caption{What is fixed at finite lattice spacing and what is left to the
continuum limit when the phase of the chiral fermion weight is taken from the
bosonized lattice theory (two-dimensional $U(1)$ theories, $Q=0$). Here $e$ is
the gauge coupling and $q_{\max}$ the largest charge. Entries with an order in
$a$ or a median value are numerical results for the backgrounds and
ensembles described in the text; the others are exact.}
\label{tab:status}
\small
\begin{tabular}{>{\raggedright\arraybackslash}p{0.34\textwidth}>{\raggedright\arraybackslash}p{0.36\textwidth}>{\raggedright\arraybackslash}p{0.20\textwidth}}
\toprule
&status&where\\
\midrule
\multicolumn{3}{l}{\textit{Fixed at finite lattice spacing}}\\ \addlinespace[2pt]
gauge invariance, anomaly cancellation&exact&Ref.~\cite{Morikawa:2024zyd}\\ \addlinespace[4pt]
spin structure&supplied by the Arf sign \eqref{eq:arf}&Sect.~\ref{sec:spin}\\ \addlinespace[4pt]
radius of the boson&must be the free-fermion one; not corrected by the
continuum limit&Sect.~\ref{sec:stiff}\\ \addlinespace[4pt]
phase, statement (A)&exact, no counterterm&Theorem~\ref{thm:phase}\\ \addlinespace[4pt]
phase on rough gauge fields&exact for $Q=0$ and no plaquette at $-1$&Proposition~\ref{prop:interp}\\
\midrule
\multicolumn{3}{l}{\textit{Left to the continuum limit}}\\ \addlinespace[2pt]
modulus (lattice fermions)&converges as $a^2$&Sect.~\ref{sec:mod}\\ \addlinespace[4pt]
continuity of the hybrid weight (B1), uniformity of $\Delta\Gamma_a$ (B2)&fail at
finite $a$&Proposition~\ref{prop:obs}\\ \addlinespace[4pt]
convergence of the hybrid weight (B3)&equivalent to uniform convergence of
the modulus; order $a^2$ on the backgrounds examined&Eq.~\eqref{eq:supnorm}\\ \addlinespace[4pt]
lattice $\eta$ phase of fermions&order $a^2$ away from zeros; median of the
deviation induced by the transverse field $\simeq0.025\,(q_{\max}ea)^2$ on
Gaussian ensembles&Sect.~\ref{sec:eta}\\ \addlinespace[4pt]
links $U^q$ of each flavor&determine the field only if
$|F_{12}|<\pi/q$&Proposition~\ref{prop:string}\\
\bottomrule
\end{tabular}
\end{table}

\textit{Fixed at finite lattice spacing: the phase.}
Theorems~\ref{thm:villain} and~\ref{thm:phase} show that (A) holds
\textit{exactly}, with $\Scounter=0$ and $\varepsilon_a=0$, at any lattice
spacing. No smoothness of the gauge field is required; the statement holds
for every lattice gauge field with $Q=0$ and no plaquette equal to $-1$, and
$\PhiB$ is then nothing but the phase of continuum Weyl fermions coupled to
the interpolated lattice field (Proposition~\ref{prop:interp}). Two data,
however, must be correct at finite lattice spacing, because the continuum
limit does not correct them: one is the spin structure, which the bosonic
theory does not carry by itself and which is supplied by a $\bbZ_2$ quadratic
refinement in the winding sum; the other is the radius of the boson, which is
exactly marginal. With the admissibility condition of
Ref.~\cite{Morikawa:2024zyd}, the radius has to be
tuned~\cite{Morikawa:2024zyd,Janke:1993va}, and we compute the renormalized
radius in Sect.~\ref{sec:stiff}; we therefore take the boson in the
Villain-type form~\cite{Sulejmanpasic:2019ytl,Gorantla:2021svj}, in which its
link variables are not bounded and the radius is not renormalized.

\textit{Left to the continuum limit: the modulus.} For (B), the outcome
depends on the reading. We find numerically that the zeros of a lattice
modulus are displaced from the vortices of the bosonic phase on non-flat
backgrounds, and Proposition~\ref{prop:obs} turns this observation into an
obstruction; that is, the hybrid weight is then discontinuous, and no
continuous counterterm, real or imaginary, removes the discontinuity. (B1)
and (B2) thus fail at every lattice spacing. Because the bosonic phase is
exact, however, the distance of $\Zhyb$ from $\Wref$ equals that of its
modulus from $|\Wref|$ [Eq.~\eqref{eq:supnorm}]. Reading (B3) is therefore
equivalent to the uniform convergence of the modulus, and our results on all
smooth backgrounds that we examined are consistent with it at order $a^2$. On
the other hand, the phase of a lattice fermion weight does not converge
uniformly where its zeros are displaced (Sect.~\ref{sec:zeros}). Note that
this is not in conflict with the matching theorem of Ref.~\cite{Liu:2026mat},
which concerns paths with a uniform Dirac gap; the obstruction sits at the
zeros of the determinant, where the gap closes.

\textit{A benchmark for the lattice $\eta$ phase.} Since the phase is known
exactly on every gauge field of the $Q=0$ sector, smooth or rough, it provides
a benchmark for a lattice $\eta$ invariant where no other reference is
available. In Sect.~\ref{sec:eta}, we apply it to the phase of the lattice
partition function of Ref.~\cite{Yonekura:2026sec}. On flat and on smooth
non-flat backgrounds, that phase converges as $a^2$ without counterterms,
away from the zeros of the determinant, and its leading artifacts follow in
closed form from a single term of the lattice Weyl operator. On Gaussian
ensembles of rough gauge fields with coupling $\beta=1/(ea)^2$, the median of
its deviation induced by the transverse field is about
$0.025\,q_{\max}^2/\beta$ in the weak-field regime and
vanishes as $a^2$ at fixed physical volume; the root-mean-square deviation is
larger, because the phase converges slowly for torons close to its vortices.
On our lattices, however, the phase depends on the extension to three
dimensions for $\beta\lesssim q_{\max}^2$ and is no longer a function of the
two-dimensional field. Part of this limitation does not depend on the
operator: the links $U^q$ through which a lattice fermion of charge $q$
couples determine the field seen by a continuum fermion if no plaquette angle
exceeds $\pi/q$, and in general not otherwise
(Proposition~\ref{prop:string}); an operator that sees the gauge field only
through $U^q$ cannot resolve such fields, no matter how its lattice
derivative is improved. The boson, on the other hand, couples to the
real-valued field strength of the fundamental links.

The logical status of our results is as follows.
Propositions~\ref{prop:dec}--\ref{prop:string} and
Theorems~\ref{thm:villain} and~\ref{thm:phase} are exact statements about the
lattice action of Ref.~\cite{Morikawa:2024zyd} and its Villain-type form. It
is well known that such actions are Gaussian and exactly
solvable~\cite{Gorantla:2021svj,Berkowitz:2023pnz,Seifnashri:2026es}; what
Theorems~\ref{thm:villain} and~\ref{thm:phase} provide is the Euclidean
partition function in an arbitrary background gauge field with a fixed spin
structure, and the comparison of its phase with that of the continuum Weyl
determinant. The statements on the admissible formulation
(Sect.~\ref{sec:stiff}), on the fermionic modulus (Sect.~\ref{sec:mod}), and
on the lattice $\eta$ phase (Sect.~\ref{sec:eta}) combine closed-form
free-field expressions with numerical evaluations. The exact identities of
this paper were, in addition, checked numerically to machine precision
(Appendix~\ref{app:num}).

In the $Q=0$ sector of an Abelian theory, the reference phase turns out to
depend on the gauge field only through its two holonomies; the test of (A)
thus reduces to a finite-dimensional problem on the ``toron'' torus. This
makes the Abelian $Q=0$ sector a stringent but limited testing ground: the
exactness and robustness of the bosonic phase and the limits found for the
fermionic constructions are genuine, whereas the positive results do not yet
probe sectors with fermion zero modes or non-Abelian gauge groups. Two caveats
should be stated at the outset. First, the robustness belongs to the phase and
to the bosonic theory as a whole; the hybrid weight \eqref{eq:hyb} inherits
the limitations of its fermionic modulus. Secondly, the division of
Table~\ref{tab:status} is not universal; in non-Abelian models, the
free-fermion point is an isolated, attractive fixed point, so that the
counterpart of the radius moves from the first group to the second. We return
to both points in Sect.~\ref{sec:concl}.

The rest of this paper is organized as follows.
Sections~\ref{sec:ref}--\ref{sec:rough} and Sect.~\ref{sec:mod} contain the
exact results: the reference weight (Sect.~\ref{sec:ref}), the exact
decomposition of the bosonized lattice theory (Sect.~\ref{sec:lat}), the
exact phase equivalence and its extension to rough gauge fields
(Sects.~\ref{sec:spin}--\ref{sec:rough}), and the obstruction for the hybrid
weight (Sect.~\ref{sec:mod}), whose only numerical input is the displacement
of the zeros. They can be read independently of the rest.
Section~\ref{sec:radius} concerns the radius and is mostly numerical. In
Sect.~\ref{sec:eta}, we use the exact phase as a benchmark for the lattice
$\eta$ phase; the results are summarized in Table~\ref{tab:etasum}, and
Sect.~\ref{sec:origin} together with Appendix~\ref{app:a2}, on the origin of
the artifacts of order $a^2$, may be skipped by readers who are interested
only in the benchmark itself. Section~\ref{sec:concl} is devoted to
conclusions and outlook.
\section{Reference weight in the continuum}
\label{sec:ref}
\subsection{Model and conventions}
We follow the conventions of Ref.~\cite{Morikawa:2024zyd}. There are $N_f$
Dirac fermions $\psi_\alpha$ with covariant derivative
$\partial_\mu+\rmi A_\mu(q_{R,\alpha}P_R+q_{L,\alpha}P_L)$, and
\begin{equation}
 q_{V,\alpha}=\tfrac12(q_{R,\alpha}+q_{L,\alpha}),\qquad
 q_{A,\alpha}=\tfrac12(q_{R,\alpha}-q_{L,\alpha}),\qquad
 \sum_\alpha(q_{R,\alpha}^2-q_{L,\alpha}^2)=4\sum_\alpha q_{V,\alpha}q_{A,\alpha}=0.
\label{eq:charges}
\end{equation}
We assume integer $q_{V,\alpha}$ and $q_{A,\alpha}$. For the 3-4-5-0 model
with left-handed charges $(3,4)$ and right-handed charges $(5,0)$ this fixes
the pairing
\begin{equation}
 (q_R,q_L)=(5,3),\ (0,4)\quad\Longrightarrow\quad(q_V,q_A)=(4,1),\ (2,-2).
\label{eq:3450}
\end{equation}
Spacetime is a torus of size $L_1\times L_2$ with aspect ratio
$t\equiv L_2/L_1$, and $s=(s_1,s_2)$ with $s_\mu\in\{0,1\}$ denotes the spin
structure: $s_\mu=0$ ($1$) for antiperiodic (periodic) fermions in the
direction~$\mu$, so that $\Arf(s)=s_1s_2$. In the sector $Q=0$ the gauge
potential has the Hodge decomposition
\begin{equation}
 A_\mu(x)=\frac{2\pi h_\mu}{L_\mu}+\partial_\mu\chi(x)
 +\epsilon_{\mu\nu}\partial_\nu\omega(x),\qquad F_{12}=-\partial^2\omega,
\label{eq:hodge}
\end{equation}
where small gauge transformations shift $\chi$ and large ones shift the
\textit{toron} $h=(h_1,h_2)$ by integers.

\subsection{Exact weight for $Q=0$}
For a right-moving Weyl fermion of charge $q$ in a flat background, the
operator formalism gives the zero-mode sum
\begin{align}
 F_q(h)&\equiv\sum_{n\in\bbZ+s_1/2}
 \exp\bigl[\rmi\pi s_2n-\pi t(n+qh_1)^2+2\pi\rmi\,qh_2n\bigr]
\notag\\
 &=\rme^{-2\pi\rmi qh_1(s_2/2+qh_2)}\,
 \vartheta\!\begin{bmatrix}\frac{s_1}{2}+qh_1\\[2pt]\frac{s_2}{2}+qh_2\end{bmatrix}\!(0|\rmi t),
\label{eq:Fq}
\end{align}
with
$\vartheta\bigl[\begin{smallmatrix}a\\b\end{smallmatrix}\bigr](z|\tau)
=\sum_{n\in\bbZ}\exp[\rmi\pi\tau(n+a)^2+2\pi\rmi(n+a)(z+b)]$, and a left-mover
gives $\overline{F_q(h)}$~\cite{Alvarez-Gaume:1986rcs}. For a general $Q=0$
background, $\bar\partial+\rmi q\bar A$ is related to the flat operator by the
complexified gauge transformation $\rme^{-\rmi q(\chi+\rmi\omega)}$, so that the
determinant changes only by the anomaly functional, which is local and
quadratic and has no cross term with the constant mode $h$. Its imaginary
part, $\propto q^2\int\chi F_{12}$, cancels between the two chiralities under
Eq.~\eqref{eq:charges}. Hence (see also Ref.~\cite{Sachs:1991en} for the
vector-like case)
\begin{equation}
 \Wref[A;s]=\exp\Bigl\{-c\int\rmd^2x\,F_{12}\frac{1}{-\partial^2}F_{12}\Bigr\}
 \prod_\alpha Z_\alpha(h;s),
\label{eq:Wref}
\end{equation}
\begin{equation}
 Z_\alpha(h;s)=\frac{(-1)^{s_1s_2}}{|\eta(\rmi t)|^2}\,
 F_{q_{R,\alpha}}(h)\,\overline{F_{q_{L,\alpha}}(h)},\qquad
 c\equiv\frac{1}{4\pi}\sum_\alpha\bigl(q_{R,\alpha}^2+q_{L,\alpha}^2\bigr),
\label{eq:Zalpha}
\end{equation}
where $\eta$ is the Dedekind function; $c=50/(4\pi)$ for
Eq.~\eqref{eq:3450}. Three properties of Eq.~\eqref{eq:Wref} are essential in
what follows.

\textit{(a) The phase depends on the toron only.} The first factor is real and
positive, so $\Phiref[A;s]=\Phiref(h;s)$. The second functional derivative of
$\arg\Wref$ with respect to $A_\mu(x)$ and $A_\nu(y)$ is therefore independent
of $x-y$ and of order $1/(L_1L_2)$.

\textit{(b) Large gauge invariance.} From Eq.~\eqref{eq:Fq},
$F_q(h+\hat2)=\rme^{\rmi\pi qs_1}F_q(h)$ and
$F_q(h+\hat1)=\rme^{-\rmi\pi qs_2-2\pi\rmi q^2h_2}F_q(h)$. A single flavor thus
picks up $\rme^{-2\pi\rmi(q_R^2-q_L^2)h_2}$ under $h_1\to h_1+1$, the torus form
of the anomaly, while $\prod_\alpha Z_\alpha$ is strictly periodic in $h$ for
anomaly-free charges with integer $q_{A,\alpha}$.

\textit{(c) Zeros and vortices.} The function $F_q(h)$ vanishes if and only if
$qh_\mu\equiv(1-s_\mu)/2$ mod~1 for $\mu=1$, $2$; around each such point the
phase of $F_q$ winds once. For the 3-4-5-0 model with $s=(0,0)$ the weight
vanishes at $25$ points where $\Phiref$ has winding $+1$ (charge~5) and at
$9+16$ points with winding $-1$ (charges~3 and~4); one point of each kind
coincides at $h=(\frac12,\frac12)$, leaving $24+24$ vortices
[Fig.~\ref{fig:phase}(a)]. For $s=(1,1)$ the neutral fermion has a zero mode
and $\Wref\equiv0$; we exclude this case.

The only gauge-invariant local counterterms of dimension two or less are the
cosmological constant and $\rmi\theta\int F_{12}/2\pi=\rmi\theta Q$. In the
sector $Q=0$ none of them affects the phase, so that statement~(A) reduces to
\begin{equation}
 \PhiB[U;s]=\mathrm{const}\times\Phiref\bigl(h(U);s\bigr)
 \qquad(Q=0),
\label{eq:Acrit}
\end{equation}
up to corrections that vanish as $a\to0$. Any residual dependence of the ratio
on $h$ is an obstruction.

\section{Bosonized lattice theory: exact decomposition}
\label{sec:lat}
\subsection{Action and lifted variables}
Let $\Lambda$ be an $N_1\times N_2$ periodic square lattice, $t=N_2/N_1$, with
forward and backward differences $\Delta_\mu$ and $\Delta_\mu^*$ and lattice
units $a=1$. The link variables are $U(n,\mu)=\rme^{\rmi A_\mu(n)}$,
$-\pi<A_\mu(n)\le\pi$, with field strength
$F_{12}=\Delta_1A_2-\Delta_2A_1+2\pi N_{12}\in(-\pi,\pi]$,
$N_{12}(n)\in\bbZ$. The bosonized theory~\cite{Morikawa:2024zyd} has compact
scalars $\rme^{\rmi\phi_\alpha(n)}$ with covariant differences
\begin{equation}
 D\phi_\alpha(n,\mu)\equiv\frac1\rmi\ln\bigl[\rme^{-\rmi\phi_\alpha(n)}
 U(n,\mu)^{2q_{A,\alpha}}\rme^{\rmi\phi_\alpha(n+\hat\mu)}\bigr]
 =\Delta_\mu\phi_\alpha(n)+2q_{A,\alpha}A_\mu(n)+2\pi\ell_{\alpha,\mu}(n),
\label{eq:Dphi}
\end{equation}
$\ell_{\alpha,\mu}(n)\in\bbZ$, and, in the absence of excised regions, the
action
\begin{align}
 \vsub{S}{B}&=\sum_\alpha\sum_{n\in\Lambda}\Bigl\{
 \frac{R^2}{4\pi}\sum_\mu\bigl[D\phi_\alpha(n,\mu)\bigr]^2
 +\frac{\rmi q_{V,\alpha}}{2\pi}\sum_{\mu,\nu}\epsilon_{\mu\nu}
 A_\mu(n)D\phi_\alpha(n+\hat\mu,\nu)
\notag\\
 &\qquad\qquad\qquad{}
 +\rmi q_{V,\alpha}N_{12}(n)\phi_\alpha(n+\hat1+\hat2)\Bigr\}.
\label{eq:SB}
\end{align}
The configurations are restricted by the admissibility condition
\begin{equation}
 \sup_{n,\mu}|D\phi_\alpha(n,\mu)|<\epsilon,\qquad0<\epsilon<\frac\pi2,
\label{eq:adm}
\end{equation}
together with bounds on $|F_{12}|$; these guarantee the lattice Bianchi
identity
$\Delta_1D\phi_\alpha(n,2)-\Delta_2D\phi_\alpha(n,1)=2q_{A,\alpha}F_{12}(n)$
and hence a conserved winding (vector) charge. For anomaly-free charges
$\rme^{-\vsub{S}{B}}$ is exactly gauge invariant~\cite{Morikawa:2024zyd}. The
free Dirac fermion corresponds to $R^2=1/2$ in the classical continuum limit.

It is useful to regard Eq.~\eqref{eq:Dphi} as a statement about the pair
$(\phi_\alpha,\ell_\alpha)$ of a real scalar and an integer link field modulo
$\phi_\alpha\to\phi_\alpha+2\pi k_\alpha$,
$\ell_\alpha\to\ell_\alpha-\Delta k_\alpha$. In these variables the model is
the Villain-type theory with the flatness constraint
$\Delta_1\ell_{\alpha,2}-\Delta_2\ell_{\alpha,1}=2q_{A,\alpha}N_{12}$
[equivalent to the Bianchi identity; in the modified Villain
formulation~\cite{Sulejmanpasic:2019ytl,Gorantla:2021svj} it is imposed by a
Lagrange multiplier, which is the dual scalar
of Ref.~\cite{Berkowitz:2023pnz}], supplemented by the hard wall
\eqref{eq:adm}. We thus consider the one-parameter family
$0<\epsilon\le\infty$ at once, the constraint being imposed explicitly for
$\epsilon\ge\pi/2$: $\epsilon<\pi/2$ is the formulation of
Ref.~\cite{Morikawa:2024zyd}, and $\epsilon=\infty$ will be called the
\textit{Villain form}.

\subsection{Hodge decomposition of the action}
Take $Q=0$. Then the links admit a real lift $A_\mu(n)\in\bbR$,
$\rme^{\rmi A_\mu(n)}=U(n,\mu)$, with $N_{12}=0$, unique up to closed integer
shifts; for anomaly-free charges the weight $\rme^{-\vsub{S}{B}}$ evaluated with
any such lift coincides with the original one (Appendix~\ref{app:proof}). We
decompose
\begin{equation}
 A_\mu(n)=\frac{2\pi h_\mu}{N_\mu}+\Delta_\mu\chi(n)
 +\epsilon_{\mu\nu}\Delta^*_\nu\omega(n),\qquad
 F_{12}=-\Box\omega,\qquad\Box\equiv\sum_\mu\Delta^*_\mu\Delta_\mu,
\label{eq:lathodge}
\end{equation}
so that $h_\mu=(2\pi N_\nu)^{-1}\sum_nA_\mu(n)$ ($\nu\ne\mu$) is defined
modulo~1 and is gauge invariant; it is the average over the transverse
coordinate of the phases of the Polyakov loops. Because $D\phi_\alpha$ is a
real 1-cochain whose curl is $2q_{A,\alpha}F_{12}$, it decomposes as
\begin{equation}
 D\phi_\alpha(n,\mu)=\Delta_\mu\sigma_\alpha(n)
 +\frac{2\pi v_{\alpha,\mu}}{N_\mu}
 +2q_{A,\alpha}\epsilon_{\mu\nu}\Delta^*_\nu\omega(n),
 \qquad v_\alpha=w_\alpha+2q_{A,\alpha}h,
\label{eq:Dphidec}
\end{equation}
where $w_\alpha\in\bbZ^2$ are the winding numbers of $\phi_\alpha$ and
$\sigma_\alpha$ is a real periodic field,
$\sigma_\alpha=\phi_\alpha+2q_{A,\alpha}\chi+2\pi k_\alpha
-2\pi\sum_\mu w_{\alpha,\mu}n_\mu/N_\mu$ for a suitable integer field
$k_\alpha$. The map from the pairs $(\phi_\alpha,\ell_\alpha)$, taken modulo the
integer gauge redundancy $\phi_\alpha\to\phi_\alpha+2\pi k_\alpha$,
$\ell_\alpha\to\ell_\alpha-\Delta k_\alpha$, subject to the flatness
constraint, to $(w_\alpha,\sigma_\alpha)$, where $\sigma_\alpha$ is a real
field defined modulo a shift by $2\pi$ common to all sites, is a bijection
with unit Jacobian; for $\epsilon<\pi/2$, where $\ell_\alpha$ is determined by
$\phi_\alpha$, this is a map from $\{\rme^{\rmi\phi_\alpha(n)}\}$. We write
$(f,g)\equiv\sum_nf(n)g(n)$ and $G\equiv(-\Box)^{-1}$ on functions of zero
mean.

\begin{proposition}[Exact decomposition]\label{prop:dec}
For every lattice gauge field with $Q=0$ and every $0<\epsilon\le\infty$,
\begin{align}
 \vsub{S}{B}&=\sum_\alpha\Bigl\{
 \frac{R^2}{4\pi}\sum_{n,\mu}\bigl[\Delta_\mu\sigma_\alpha(n)\bigr]^2
 +\frac{\rmi q_{V,\alpha}}{2\pi}\sum_nF_{12}(n)\sigma_\alpha(n+\hat1+\hat2)
\notag\\
 &\qquad{}+\pi R^2\Bigl[t\,v_{\alpha,1}^2+\frac{v_{\alpha,2}^2}{t}\Bigr]
 +2\pi\rmi q_{V,\alpha}\bigl(h_1w_{\alpha,2}-h_2w_{\alpha,1}\bigr)
\notag\\
 &\qquad{}+\frac{R^2q_{A,\alpha}^2}{\pi}(F_{12},GF_{12})
 -\frac{\rmi q_{V,\alpha}q_{A,\alpha}}{\pi}(\chi,F_{12})\Bigr\}
\label{eq:dec}
\end{align}
modulo $2\pi\rmi\bbZ$. The last term cancels in the sum over flavors for
anomaly-free charges.
\end{proposition}
The proof (Appendix~\ref{app:proof}) uses only the Leibniz rule of the lattice
cup product, the orthogonality of the Hodge components, and the identity
$\sum_nC\cup C=0$ for the coexact part
$C_\mu=\epsilon_{\mu\nu}\Delta^*_\nu\omega$. The decomposition isolates the
three ways in which the gauge field enters: a source $F_{12}$ for the
fluctuation $\sigma_\alpha$, a twist $2q_{A,\alpha}h$ of the winding
numbers, and a topological coupling of the toron to the windings, which is
the only imaginary term that survives for $F_{12}=0$. All of them are exact
at finite lattice spacing; the admissibility condition affects only the
integration domain.

\subsection{Flat backgrounds for general $\epsilon$}
\begin{proposition}[Toron structure]\label{prop:toron}
For $F_{12}=0$ and anomaly-free charges,
\begin{equation}
 \ZB(h)=\prod_\alpha\sum_{w\in\bbZ^2}
 \rme^{-2\pi\rmi q_{V,\alpha}(h_1w_2-h_2w_1)}\,
 \cZ_\epsilon(w+2q_{A,\alpha}h),
\label{eq:toronZ}
\end{equation}
where
$\cZ_\epsilon(v)=\int\prod_n\rmd\sigma(n)\prod_{n,\mu}
\rho_\epsilon\bigl(\Delta_\mu\sigma(n)+2\pi v_\mu/N_\mu\bigr)\ge0$,
$\rho_\epsilon(b)=\rme^{-R^2b^2/4\pi}\theta(\epsilon-|b|)$, is the partition
function of the constrained scalar with boundary conditions twisted by
$2\pi v_\mu$. It is even in $v$, vanishes for $|v_\mu|\ge\epsilon N_\mu/2\pi$,
and is log-concave in $v$ for $R^2\ge0$.
\end{proposition}
This follows from Eq.~\eqref{eq:dec} and the bijection above; log-concavity is
the Pr\'ekopa--Leindler property of marginals of log-concave functions. The
phases in Eq.~\eqref{eq:toronZ} are topological and free of lattice
artifacts. All the dynamics resides in the positive weights
$\cZ_\epsilon(v)$, whose large-volume behavior at fixed $v$ defines the
renormalized radius (stiffness),
\begin{equation}
 \frac{\cZ_\epsilon(v)}{\cZ_\epsilon(0)}\xrightarrow{N_\mu\to\infty}
 \exp\Bigl\{-\pi\Reff^2\Bigl[t\,v_1^2+\frac{v_2^2}{t}\Bigr]\Bigr\}.
\label{eq:Reff}
\end{equation}

\subsection{Closed form in the Villain form}
For $\epsilon=\infty$ the integral over $\sigma_\alpha$ in Eq.~\eqref{eq:dec}
is Gaussian, the source term gives
$\exp\{-(q_{V,\alpha}^2/4\pi R^2)(F_{12},GF_{12})\}$, and
$\cZ_\infty(v)\propto\exp\{-\pi R^2[tv_1^2+v_2^2/t]\}$ exactly.
\begin{theorem}[Villain form]\label{thm:villain}
For $\epsilon=\infty$, $R^2>0$, anomaly-free charges, and any lattice gauge
field with $Q=0$,
\begin{equation}
 \ZB[U]=\cN\exp\Bigl\{-c_R\,(F_{12},GF_{12})\Bigr\}
 \prod_\alpha\Theta_\alpha(h),\qquad
 c_R\equiv\sum_\alpha\Bigl[\frac{R^2q_{A,\alpha}^2}{\pi}
 +\frac{q_{V,\alpha}^2}{4\pi R^2}\Bigr],
\label{eq:villain}
\end{equation}
\begin{equation}
 \Theta_\alpha(h)\equiv\sum_{w\in\bbZ^2}\exp\Bigl\{
 -\pi R^2\Bigl[t(w_1+2q_{A,\alpha}h_1)^2+\frac{(w_2+2q_{A,\alpha}h_2)^2}{t}\Bigr]
 -2\pi\rmi q_{V,\alpha}(h_1w_2-h_2w_1)\Bigr\},
\label{eq:Theta}
\end{equation}
where $\cN$ is independent of $U$.
\end{theorem}
Equation~\eqref{eq:villain} has exactly the structure of the continuum weight
\eqref{eq:Wref}: a positive Gaussian factor in the field strength times a
function of the toron, with $c_{1/2}=c$. The toron function \eqref{eq:Theta}
is identical to its continuum counterpart on a torus with $t=N_2/N_1$; the
only lattice artifact in $\ZB$ is the replacement of $(-\partial^2)^{-1}$ by
$G$ in a real factor. In particular, \textit{the phase of $\ZB[U]$ is a
function of $h(U)$ alone and has no lattice artifacts at all.}

\section{The phase: what is fixed at finite lattice spacing}
\label{sec:phase}
By Theorem~\ref{thm:villain} the phase of the bosonic partition function is a
function of the toron alone. Whether it is the phase of the fermions depends
on two data that the continuum limit does not adjust, the spin structure and
the radius. When both are right, the two phases coincide at any lattice
spacing and for arbitrarily rough gauge fields.

\subsection{Fixing the spin structure}
\label{sec:spin}
A Poisson resummation of Eq.~\eqref{eq:Theta} at $R^2=1/2$
(Appendix~\ref{app:poisson}) gives
\begin{equation}
 \Theta_\alpha(h)=\sqrt{2t}\,\rme^{\rmi\pi(q_{R,\alpha}^2-q_{L,\alpha}^2)h_1h_2}\,
 \frac12\sum_{s'\in\{0,1\}^2}(-1)^{s_1's_2'}
 F^{(s')}_{q_{R,\alpha}}(h)\,\overline{F^{(s')}_{q_{L,\alpha}}(h)},
\label{eq:spinsum}
\end{equation}
where the superscript indicates the spin structure in Eq.~\eqref{eq:Fq}. As
is well known, the compact boson is the Dirac fermion summed over spin
structures, and Ref.~\cite{Morikawa:2024zyd} is explicit about this. With
several flavors the sum is over an \textit{independent} spin structure for each
flavor, so $\ZB$ is not even the spin-structure sum of the fermionic theory.
This is also the situation of the lattice theories of
Refs.~\cite{DeMarco:2023hoh,Berkowitz:2023pnz}; the latter states explicitly
that it considers the variant of the model with gauged fermion parity. Such a
theory is a consistent lattice chiral gauge theory in its own right. The
phase of a fermion determinant, however, depends on the spin structure. This
is global information that the bosonic theory does not contain, and it has
to be supplied.

The fermionic theory with spin structure $s$ is recovered from the boson by
gauging, for each flavor, the $\bbZ_2$ subgroup of the winding (vector)
symmetry with a flat gauge field $t_\alpha\in H^1(T^2,\bbZ_2)$ weighted by the
Arf invariant~\cite{Karch:2019lnn}. On the lattice the coupling to $t_\alpha$
multiplies the summand of Eq.~\eqref{eq:toronZ} by
$(-1)^{t_{\alpha,1}w_2+t_{\alpha,2}w_1}$, and
\begin{equation}
 \frac12\sum_{t\in\{0,1\}^2}(-1)^{\Arf(s+t)+\Arf(s)}(-1)^{t_1w_2+t_2w_1}
 =(-1)^{(w_1+s_1)(w_2+s_2)}.
\label{eq:arf}
\end{equation}
Fixing the spin structure therefore amounts to inserting the sign
\eqref{eq:arf}, a $\bbZ_2$ quadratic refinement of the intersection pairing of
the windings, into the winding sum of every flavor. We define $\ZB^{[s]}$ by
this insertion. The sign is a gauge-invariant functional of the lattice
fields: $v_{\alpha,\mu}=(2\pi N_\nu)^{-1}\sum_nD\phi_\alpha(n,\mu)$ is gauge
invariant, $h$ is defined modulo~1, and the parity of
$w_\alpha=v_\alpha-2q_{A,\alpha}h$ is unambiguous for integer $q_{A,\alpha}$.
It is a global factor; a manifestly local representation is obtained by
keeping $t_\alpha$ as a dynamical flat $\bbZ_2$ gauge field on the dual
lattice coupled to the Arf (Kitaev-chain) invertible
theory~\cite{Gaiotto:2015zta}.

In the Hamiltonian formalism the same step is the fermionization of the
modified Villain model by a fermionic gauging of its winding $\bbZ_2$
symmetries, through which the fermionic 3-4-5-0 lattice gauge theory was
obtained in Ref.~\cite{Seifnashri:2026es}; the bosonized theory used there,
two compact bosons at $R^2=1/2$ with charges $(8,4)$ and $(-1,2)$, is the one
considered here, with $2q_{V,\alpha}=(8,4)$ and $-q_{A,\alpha}=(-1,2)$. It
was observed there that for the flavor with odd charges this $\bbZ_2$ is a
subgroup of the gauge group. In the present language,
\begin{equation}
 \prod_\alpha Z_\alpha\bigl(h+\tfrac12\hat\mu;s^{(\alpha)}\bigr)
 =\pm\prod_\alpha Z_\alpha\bigl(h;s^{(\alpha)}+\delta_{\alpha1}\hat\mu\bigr),
\label{eq:halfshift}
\end{equation}
where $s^{(\alpha)}$ is the spin structure of the flavor $\alpha$ and
$\alpha=1$ is the flavor $(q_R,q_L)=(5,3)$: a shift of the toron by half a
period changes the spin structure of that flavor only. After the integration
over the gauge field the spin structure of the first flavor is therefore
immaterial. For a fixed background, which is our concern here, the sign
\eqref{eq:arf} is needed for both flavors.

\begin{figure}[t]
\centering
\includegraphics[width=0.92\textwidth]{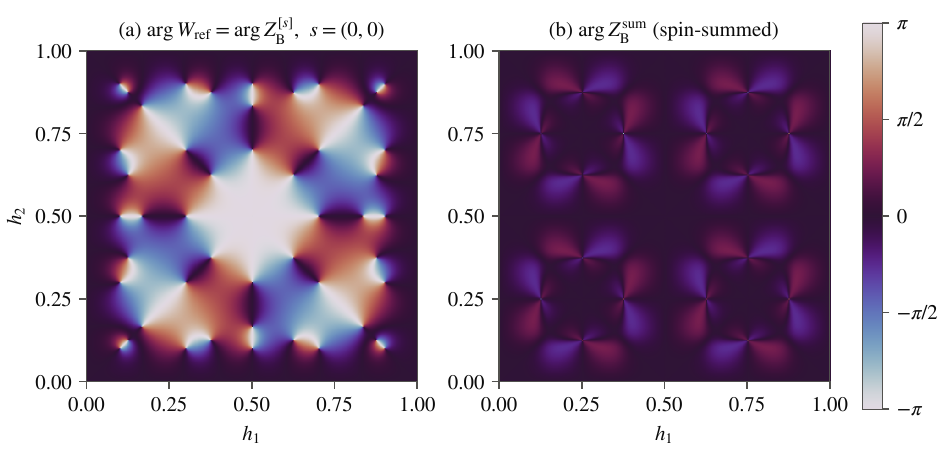}
\caption{Phase of the toron-dependent factor of the weight for the 3-4-5-0
model at $t=1$. (a)~Continuum Weyl fermions with spin structure $s=(0,0)$,
Eqs.~\eqref{eq:Wref} and \eqref{eq:Zalpha}; by Theorem~\ref{thm:phase} this is
also the phase of the lattice bosonic partition function with the
quadratic-refinement sign, at any lattice size. (b)~Spin-summed bosonic
partition function, Eq.~\eqref{eq:spinsum}. The $24+24$ vortices of (a) are
absent in (b), which vanishes, without winding, at $16$ points.
(b) is the phase that the bosonic theory gives without the sign~\eqref{eq:arf}; with the sign it coincides with (a).}
\label{fig:phase}
\end{figure}

The sign is essential. Without it the phase is that of Eq.~\eqref{eq:spinsum},
and
\begin{equation}
 \frac{\vsup{\PhiB}{sum}(h)}{\Phiref(h;s)}
 =\operatorname{phase}\left[\prod_\alpha\frac{\frac12\sum_{s'}(-1)^{s_1's_2'}
 F^{(s')}_{q_{R,\alpha}}\overline{F^{(s')}_{q_{L,\alpha}}}}
 {(-1)^{s_1s_2}F^{(s)}_{q_{R,\alpha}}\overline{F^{(s)}_{q_{L,\alpha}}}}\right]
\label{eq:mismatch}
\end{equation}
is a nontrivial function of $h$. For the 3-4-5-0 model with $s=(0,0)$ the
denominator has $24+24$ vortices, whereas the numerator has none
(Fig.~\ref{fig:phase}). The numerator does vanish: by
Eq.~\eqref{eq:Theta} each $\Theta_\alpha$ is the product of two Jacobi theta
functions, one for each winding number, and for the charges \eqref{eq:3450}
the product over the flavors vanishes, for any $t$, at the $16$ points
$h\in\{\frac14,\frac34\}\times\{\frac18,\frac38,\frac58,\frac78\}$ and
$h\in\{\frac18,\frac38,\frac58,\frac78\}\times\{\frac14,\frac34\}$. At each of
them a zero of one flavor meets a zero of the other flavor with the opposite
winding, so that the phase has no winding there, although it has no limit
either. The ratio \eqref{eq:mismatch} thus has nonzero winding around $48$
points; at $t=1$ its root-mean-square phase over the torus is $1.65$, comparable to $\pi/\sqrt3$ for a
uniformly distributed angle. The difference is topological: no continuous nonvanishing factor, local or
not, relates the two phases, so that by the criterion
\eqref{eq:Acrit} the spin-summed phase cannot stand in for the phase of the
fermions with a fixed spin structure. It is a
finite-volume effect in the sense of property~(a) of Sect.~\ref{sec:ref}, but
it does not decrease with the volume at fixed $t$ because the fermions are
massless.

\subsection{Exact phase equivalence}
\label{sec:exact}
\begin{theorem}[Exact phase equivalence]\label{thm:phase}
In the Villain form at $R^2=1/2$, for anomaly-free charges with integer
$q_{V,\alpha}$ and $q_{A,\alpha}$, any $s\neq(1,1)$, and any lattice gauge
field with $Q=0$,
\begin{equation}
 \ZB^{[s]}[U]=\cN\,(2t)^{N_f/2}\exp\bigl\{-c\,(F_{12},GF_{12})\bigr\}
 \prod_\alpha(-1)^{s_1s_2}F_{q_{R,\alpha}}(h)\,\overline{F_{q_{L,\alpha}}(h)},
\label{eq:thm2}
\end{equation}
and therefore
\begin{equation}
 \PhiB^{[s]}[U]=\Phiref\bigl(h(U);s\bigr)
\label{eq:phaseeq}
\end{equation}
at any finite lattice size, with $\Phiref$ evaluated at $t=N_2/N_1$, wherever
$\ZB^{[s]}[U]\neq0$; by Eq.~\eqref{eq:thm2} both sides are defined on the same
set.
\end{theorem}
The reference in Eq.~\eqref{eq:phaseeq} is the continuum weight evaluated on
the toron $h(U)$ of the lattice field, Eq.~\eqref{eq:lathodge}, and $Q$ is the
lattice flux $\sum_nN_{12}$ of the fundamental links; neither refers to an
interpolation, and no smoothness of $U$ is assumed. The relation to continuum
gauge fields obtained by interpolation, and the situation for rough $U$, are
the subject of Sect.~\ref{sec:rough}.
\begin{proof}
By Theorem~\ref{thm:villain} it suffices to resum
$\Theta^{[s]}_\alpha(h)\equiv\sum_w(-1)^{(w_1+s_1)(w_2+s_2)}(\cdots)$, with
the summand of Eq.~\eqref{eq:Theta}. Appendix~\ref{app:poisson} shows that
\begin{equation}
 \Theta^{[s]}_\alpha(h)=\sqrt{2t}\,
 \rme^{\rmi\pi(q_{R,\alpha}^2-q_{L,\alpha}^2)h_1h_2}\,
 (-1)^{s_1s_2}F_{q_{R,\alpha}}(h)\,\overline{F_{q_{L,\alpha}}(h)}.
\label{eq:Thetas}
\end{equation}
The prefactors $\rme^{\rmi\pi(q_R^2-q_L^2)h_1h_2}$, the torus form of the
Bardeen counterterm, cancel in the product over flavors.
\end{proof}
Statement~(A) thus holds in the strongest possible form: $\Scounter=0$ and
$\varepsilon_a=0$ in Eq.~\eqref{eq:conjA}, for any interpolation $A(U)$ that
preserves the zero mode of the gauge potential. No smoothness of $U$ beyond
$Q=0$ is needed, and no higher-dimensional extension enters. The price is
that, for an Abelian theory at $Q=0$, the bosonic phase carries no information
beyond the continuum toron function.

\subsection{Rough gauge fields}
\label{sec:rough}
Theorem~\ref{thm:phase} assumes nothing about the smoothness of $U$. We now
make explicit what this means, how the result is related to continuum gauge
fields, and why a lattice fermion cannot share the property.

\textit{Domain.} The lattice flux $Q=\sum_nN_{12}(n)$ and the toron $h(U)$ are
defined through the principal branch of the plaquette angles,
$F_{12}(n)\in(-\pi,\pi]$, as in the geometric definition of the topological
charge~\cite{Luscher:1981zq}. On the set
\begin{equation}
 \mathcal{D}_0\equiv\bigl\{U\mid Q=0,\ |F_{12}(n)|<\pi\ \text{for all $n$}\bigr\}
\label{eq:D0}
\end{equation}
of gauge fields with vanishing flux and no plaquette equal to $-1$, the lift
with $N_{12}=0$, and hence $h(U)$, depends continuously on $U$, and
Eq.~\eqref{eq:thm2} holds throughout. The only singular configurations are
those with a plaquette equal to $-1$, across which $Q$ or $h$ jumps. No bound
on the size of $F_{12}$ enters, for a simple reason: in Eq.~\eqref{eq:dec} the
field strength is a source for the fluctuation $\sigma_\alpha$, whose Gaussian
integral is real and positive whatever the source, so that the phase of
$\ZB^{[s]}$ is that of the winding sum for any $F_{12}$.

\textit{Interpolated fields.} Let $A_\mu(n)$ be the lift of $U\in\mathcal{D}_0$
with $N_{12}=0$, and let $\vsup{A}{c}_\mu(x)$ be a gauge potential on the
continuum torus of size $L_\mu=aN_\mu$ that is obtained from it by an
interpolation which is linear in the link angles, covariant under lattice
translations, and preserves the average of the potential,
\begin{equation}
 \vsup{A}{c}_\mu(x)=\frac1a\sum_{n\in\Lambda}A_\mu(n)\,K_\mu(x-an),\qquad
 \int\rmd^2x\,K_\mu(x)=a^2,
\label{eq:interp}
\end{equation}
with kernels $K_\mu$ of compact support, periodized on the torus. Examples
are the bilinear interpolation, for which the field strength in the plaquette
$n$ is constant and equal to $F_{12}(n)/a^2$, and the smooth interpolation of
Ref.~\cite{Misumi:2026num}, in which the lift is fixed by the principal
plaquette angles as here.
\begin{proposition}[Interpolated field]\label{prop:interp}
Let $U\in\mathcal{D}_0$, and let $\vsup{A}{c}$ be an interpolation of the form
\eqref{eq:interp} with square-integrable field strength. Then the toron of
$\vsup{A}{c}$ is $h(U)$, and, in the Villain form at $R^2=1/2$,
\begin{equation}
 \PhiB^{[s]}[U]=\frac{\Wref[\vsup{A}{c};s]}{|\Wref[\vsup{A}{c};s]|}
\label{eq:PhiBinterp}
\end{equation}
wherever $\ZB^{[s]}[U]\neq0$, with $\Wref$ on the torus of aspect ratio
$t=N_2/N_1$.
\end{proposition}
\begin{proof}
$\vsup{A}{c}$ is a periodic potential, so that its flux vanishes, and by
Eq.~\eqref{eq:hodge} its toron is
$(2\pi L_\nu)^{-1}\int\rmd^2x\,\vsup{A}{c}_\mu(x)
=(2\pi N_\nu)^{-1}\sum_nA_\mu(n)=h_\mu(U)$ with $\nu\neq\mu$, where the
normalization in Eq.~\eqref{eq:interp} and $L_\nu=aN_\nu$ were used. By
property~(a) of Sect.~\ref{sec:ref} the phase of $\Wref[\vsup{A}{c};s]$ is
$\Phiref(h(U);s)$, and the claim follows from Theorem~\ref{thm:phase}.
\end{proof}
At $Q=0$ no local counterterm affects the phase (Sect.~\ref{sec:ref}), so that
the right-hand side of Eq.~\eqref{eq:PhiBinterp} is the phase of any
gauge-invariant definition of continuum Weyl fermions in the background
$\vsup{A}{c}$. This includes, for an interpolation of the form
\eqref{eq:interp}, the definition through the $\eta$ invariant in the
approach that couples continuum fermions to interpolated lattice
fields~\cite{Hsu:2026sm,Witten:2026note}, which was applied to the 3-4-5-0
model in Ref.~\cite{Misumi:2026num}. In this sense the bosonized lattice
theory \textit{evaluates} that phase: exactly, at finite lattice spacing,
for every interpolation of the form \eqref{eq:interp}, and without the
continuum fermions ever appearing. The moduli are different: $|\ZB^{[s]}|$ contains
$(F_{12},GF_{12})$ on the lattice and $|\Wref[\vsup{A}{c}]|$ the corresponding
continuum expression for the interpolated field strength; both factors are
real, positive, and Gaussian.

\textit{Lattice fermions.} A lattice fermion of charge $q$ couples to the links
through $U^q$. Let $F^{(q)}_{12}(n)\in(-\pi,\pi]$ be the plaquette angles of
$U^q$,
\begin{equation}
 F^{(q)}_{12}(n)=qF_{12}(n)-2\pi\nu_q(n),\qquad\nu_q(n)\in\bbZ.
\label{eq:nuq}
\end{equation}
If $\sup_n|F_{12}(n)|<\pi/q$, then $\nu_q=0$, the lift of $U^q$ is $qA$, and
$h(U^q)=qh(U)$ mod~1: the links seen by the lattice fermion describe the same
continuum field as the interpolation of $U$. Otherwise $\nu_q$ can be
nonzero; the lift of $U^q$ then differs from $qA$ by Dirac strings that join
the plaquettes with $\nu_q\neq0$, and its flux is $-\sum_n\nu_q(n)$, which
need not vanish. That such fields cannot be resolved from $U^q$ alone is
shown by the following configurations.
\begin{proposition}[$\bbZ_q$ strings]\label{prop:string}
Let $q\ge2$, $1\le\ell<N_2$, $n^{(j)}=n^{(0)}+j\hat2$ for
$j=0$, \dots, $\ell-1$, and $U\in\mathcal{D}_0$ such that the plaquette angles
$F_+\equiv F_{12}(n^{(\ell-1)})$ and $F_-\equiv F_{12}(n^{(0)}-\hat2)$ satisfy
$|F_++2\pi/q|<\pi$ and $|F_--2\pi/q|<\pi$. Let $U'$ be obtained from $U$ by
multiplying the $\ell$ links $U(n^{(j)},1)$ by $\rme^{2\pi\rmi/q}$. Then
(i)~$(U')^q=U^q$;
(ii)~$U'\in\mathcal{D}_0$, and its plaquette angles are those of $U$ except
that $F'_{12}=F_++2\pi/q$ at $n^{(\ell-1)}$ and $F'_{12}=F_--2\pi/q$ at
$n^{(0)}-\hat2$;
(iii)~$h(U')=h(U)+\ell\,\hat1/(qN_2)$ mod~1.
\end{proposition}
\begin{proof}
(i) is obvious. A rotation of the link $(n,1)$ by an angle $\theta$ changes
$F_{12}(n)$ by $+\theta$ and $F_{12}(n-\hat2)$ by $-\theta$, so that the
changes cancel between neighboring links of the stack and only the two end
plaquettes are affected. By assumption their angles remain in $(-\pi,\pi)$.
Hence $A'=A+2\pi/q$ on the $\ell$ links, and $A'=A$ elsewhere, is the lift of
$U'$ with $N_{12}=0$; this gives (ii), and (iii) follows from
$h_1=(2\pi N_2)^{-1}\sum_nA_1(n)$.
\end{proof}
By Theorem~\ref{thm:phase} and Proposition~\ref{prop:interp}, the phases of
continuum fermions on the interpolations of $U$ and of $U'$ are different: in
the toron function of a flavor of charge $q$ the argument $qh_1$ is shifted by
$\ell/N_2$, which for $\ell=N_2/2$ is the half shift of
Eq.~\eqref{eq:halfshift}. The bosonic phase follows,
$\PhiB^{[s]}[U']=\Phiref(h(U)+\ell\,\hat1/qN_2;s)$. The links $U^q$, however,
are the same for the two fields.

The bound
\begin{equation}
 \sup_n|F_{12}(n)|<\frac{\pi}{q}
\label{eq:admq}
\end{equation}
is therefore sharp in the following sense. On the set of fields
$U\in\mathcal{D}_0$ with $\sup_n|F_{12}(n)|<c$, the links $U^q$ determine the
lift $qA$ up to gauge transformations, and hence $qh(U)$ mod~1, if
$c\le\pi/q$, by the argument above. For $c>\pi/q$ they do not:
Proposition~\ref{prop:string} with $F_\pm=\mp(\pi/q-\delta)$,
$0<\delta<c-\pi/q$, gives two fields in this set with the same links $U^q$ and
values of $qh_1$ that differ by $\ell/N_2\notin\bbZ$. Equation~\eqref{eq:admq}
is thus a sufficient condition, and the weakest one of its kind, for the
links $U^q$ to determine the field. It is not a statement about every field
that violates it: whether, and by how much, a given lattice operator errs on
such a field depends on the operator and on the field, and is a question for
numerical study (Sect.~\ref{sec:roughnum}).

The limitation concerns operators that see the gauge field only through the
links $U^q$ of their own flavor. The information is not lost from the theory
as a whole. The fundamental links are part of the lattice field, and when the
charges have no common divisor they can even be recovered from the charged
links, $U=\prod_\alpha(U^{q_\alpha})^{m_\alpha}$ with
$\sum_\alpha m_\alpha q_\alpha=1$; for the 3-4-5-0 model $U=U^4(U^3)^{-1}$. A
formulation that uses this information is not subject to
Proposition~\ref{prop:string}, and we do not claim a no-go theorem for such
formulations. The extension of Sect.~\ref{sec:eta} is of this kind: its bulk
links $\exp[\rmi qf(t)A_\mu(n)]$ are built from the common lift $A_\mu$. Then,
however, the plaquette angles $qf(t)F_{12}$ of the bulk field pass through
$\pi$ at some depth $t$ wherever $|qF_{12}|>\pi$ on the boundary. The compact
field of charge $q$ has a lattice monopole there, the Hermitian Wilson
operator of that charge can lose its gap, and the phase of the lattice
partition function depends on the extension (Sect.~\ref{sec:roughnum}). Below
the bound \eqref{eq:admq} this dependence is of the size of the lattice
artifact; it grows rapidly as the bound is approached.

Equation~\eqref{eq:admq} should be distinguished from the admissibility
condition of Ref.~\cite{Luscher:1998du}. There, the bound $|F_{\mu\nu}|<\epsilon$
is imposed on the fundamental links, with $\epsilon<\pi/3$ and, for the
locality of the Ginsparg--Wilson operators that act on the links
$U^{e_\alpha}$, $|e_\alpha|\epsilon<1/30$ for every charge $e_\alpha$ (Sect.~2 of
Ref.~\cite{Luscher:1998du}); the fermion measure is then constructed with the lifted potential of the
fundamental field. That condition implies Eq.~\eqref{eq:admq} with a wide
margin, but the two conditions serve different purposes. A bound on
$|1-U^q_p|$, which is what the locality of an operator acting on $U^q$
requires, does not imply Eq.~\eqref{eq:admq}: if $U$ is smooth, the field
$U'$ of Proposition~\ref{prop:string} has the same smooth links $U^q$, but
plaquette angles $\pm2\pi/q$. Conversely, Eq.~\eqref{eq:admq} allows
plaquettes of $U^q$ close to $-1$, where a lattice Dirac operator of charge
$q$ need not be local. Equation~\eqref{eq:admq} concerns the branch of the
plaquette angles, and the admissibility condition of
Ref.~\cite{Luscher:1998du} the locality of the operators.

The boson needs neither, because it couples to the real-valued field
strength: in Eq.~\eqref{eq:dec}, $F_{12}$ and $\omega$ enter multiplied by
the charges, not modulo $2\pi$, and the invariance under shifts of
$A_\mu(n)$ by $2\pi$ is restored by the integer fields $\ell_\alpha$ and the
anomaly-cancellation condition (Appendix~\ref{app:proof}).

For orientation, in the two-dimensional $U(1)$ gauge theory with the Villain
action and coupling $\beta=1/(ea)^2$ the plaquette angles are, in the sector
$Q=0$ and up to terms of order $\rme^{-\pi^2\beta/2}$, Gaussian variables of
variance $1/\beta$ projected on vanishing sum, so that each of them has
variance $(1-1/N_1N_2)/\beta$. By the union bound, the probability that
Eq.~\eqref{eq:admq} is violated somewhere on the lattice is at most
$N_1N_2\erfc\bigl(\pi\sqrt{\beta}\big/q_{\max}\sqrt{2(1-1/N_1N_2)}\bigr)$,
and it is appreciable when
\begin{equation}
 N_1N_2\erfc\Bigl(\frac{\pi}{q_{\max}}\sqrt{\frac{\beta}{2}}\Bigr)\gtrsim1,
 \qquad\text{that is,}\qquad
 \beta\lesssim\frac{2q_{\max}^2}{\pi^2}\ln(N_1N_2),
\label{eq:betac}
\end{equation}
whereas a plaquette comes close to $-1$ only for
$\beta\lesssim(2/\pi^2)\ln(N_1N_2)$. The threshold is therefore not a
universal value of $(q_{\max}ea)^2$: at fixed $\beta$ the probability of a
violation grows with the volume. In the continuum limit of the
two-dimensional theory at fixed physical volume, however, $N_1N_2\propto\beta$,
both conditions are met with a probability that approaches one exponentially,
and the robustness of the bosonic phase is not needed for the limit to exist.
What it changes is the range of lattice spacings: $(ea)^2\lesssim1$ for the
boson, against $(q_{\max}ea)^2\ll1$ for lattice fermions.

\subsection{The radius}
\label{sec:radius}
The spin structure is discrete. The radius is the one continuous parameter
that must be right at finite lattice spacing: it is exactly marginal, so that
the continuum limit does not drive it to the free-fermion value.

\subsubsection{Dependence of the phase on the radius}
\label{sec:Rdep}
For $R^2\neq1/2$ the resummation of Eq.~\eqref{eq:Theta} no longer factorizes
into holomorphic and antiholomorphic parts (Appendix~\ref{app:poisson}); the
boson then describes fermions with a marginal current-current interaction,
and the vortices of $\PhiB^{[s]}$ move away from those of $\Phiref$. The
root-mean-square phase mismatch over the toron torus for the 3-4-5-0 model
($t=1$, $s=(0,0)$) is
\begin{center}
\begin{tabular}{cccccccc}
\toprule
$R^2$&0.50&0.52&0.55&0.60&1.0&2.0&5.0\\
rms of $\arg(\PhiB^{[s]}/\Phiref)$&0&0.03&0.23&0.34&0.59&0.75&0.84\\
\bottomrule
\end{tabular}
\end{center}
By Proposition~\ref{prop:toron} the same applies to any $\epsilon$ with
$R^2$ replaced by $\Reff^2$ of Eq.~\eqref{eq:Reff}: \textit{for the
3-4-5-0 model, statement~(A) holds if and only if $\Reff^2=1/2$}, up to
corrections to the Gaussian form \eqref{eq:Reff}. (At $Q=0$ no local
counterterm affects the phase, so the mismatch in the table cannot be
removed; we have checked the ``only if'' numerically for this model and $t=1$,
not for general charges.) In the Villain form $\Reff=R$ exactly.

\subsubsection{Admissibility and the free-fermion radius}
\label{sec:stiff}
\begin{figure}[t]
\centering
\includegraphics[width=0.62\textwidth]{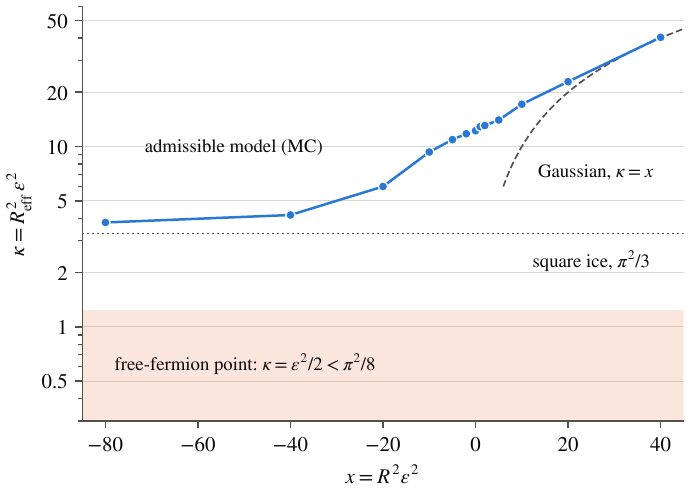}
\caption{Stiffness of the admissible lattice boson (Table~\ref{tab:kappa}).
The dashed curve is the Gaussian value $\kappa=x$ and the dotted line the
square-ice value. The shaded band is the range of $\kappa$ that would be
needed for the free-fermion radius $\Reff^2=1/2$ with $\epsilon<\pi/2$.}
\label{fig:kappa}
\end{figure}

As noted in Ref.~\cite{Morikawa:2024zyd}, for the continuum limit the radius
$R^2$ should be tuned to a specific value, not to the classical value $1/2$;
see also Ref.~\cite{Janke:1993va}. In this section, we compute the
renormalized radius $\Reff$ of the admissible formulation as a function of
$\epsilon$ and $R^2$.
Rescaling $\sigma=\epsilon\varsigma$ in $\cZ_\epsilon$ shows that
\begin{equation}
 \Reff^2=\frac{\kappa(x)}{\epsilon^2},\qquad x\equiv R^2\epsilon^2,
\label{eq:kappa}
\end{equation}
where $\kappa(x)$ is the stiffness of the model with weight
$\prod\exp[-(x/4\pi)(\Delta\varsigma)^2]\theta(1-|\Delta\varsigma|)$. For
$x\to\infty$ the wall is irrelevant and $\kappa\to x$. We determined
$\kappa(x)$ by Monte Carlo simulation from the low-momentum propagator of
$\varsigma$ (Appendix~\ref{app:num}); see Table~\ref{tab:kappa} and
Fig.~\ref{fig:kappa}. The weight of $\cZ_\epsilon$ is real and positive, so
that the simulation has no sign problem; the imaginary parts of the action
\eqref{eq:SB} involve the gauge field and do not affect the radius
(Proposition~\ref{prop:toron}). For the pure constraint, $x=0$, we find
$\kappa(0)=12.4(1)$, consistent with the fact that the
constraint-angle XY model, which coincides with the present model for
$x=0$ and $\epsilon<\pi/2$, remains in its massless phase ($\Reff^2\ge4$)
up to the critical angle
$\vsub{\delta}{c}=1.775(1)>\pi/2$~\cite{Bietenholz:2012ud,Bietenholz:2013rd}. Since
$\kappa$ increases with $x$ over the whole range of Table~\ref{tab:kappa}, we
find, for $R^2\ge0$,
\begin{equation}
 \Reff^2\ge\frac{\kappa(0)}{\epsilon^2}>\frac{12.4}{(\pi/2)^2}\simeq5.0,
\label{eq:bound}
\end{equation}
to be compared with the free-fermion value $1/2$. A negative $R^2$, which
pushes the links toward the walls and is admissible because the variables are
bounded, lowers $\kappa$ only slowly; for $x\to-\infty$ the model degenerates
into a height model of square-ice type~\cite{vanBeijeren:1977}, for which
$\kappa=\pi^2/3$ when all configurations have equal weight, and our data at
$x=-80$ give
$\kappa=3.8(2)$. The free-fermion value corresponds to
$\kappa=\epsilon^2/2<\pi^2/8\simeq1.23$, which is not reached in the range of
Table~\ref{tab:kappa}; with the action \eqref{eq:SB}, the tuning thus requires
further couplings.

Note that Eq.~\eqref{eq:kappa} is exact, whereas Eq.~\eqref{eq:bound} rests
on the Monte Carlo value of $\kappa(0)$ and on the monotonicity of
$\kappa(x)$ observed in Table~\ref{tab:kappa}; it applies to the action
\eqref{eq:SB}, which has a single stiffness parameter, in the range
$-80\le x\le40$. Further couplings that favor rough configurations, of which
$x<0$ is the simplest example, lower $\kappa$, and we have not explored them.

The value of $\kappa(0)$ can be checked against the literature, by a
measurement that is independent of ours: the helicity modulus is the response
of the free energy to a twist of the boundary conditions, i.e.\ the
curvature of $\ln\cZ_\epsilon(v)$ in Eq.~\eqref{eq:Reff}, whereas we use the
low-momentum propagator. In the
absence of vortices the rescaling that leads to Eq.~\eqref{eq:kappa} gives
the dimensionless helicity modulus of the constraint-angle XY model as
$\bar\Upsilon(\delta)=\kappa(0)/2\pi\delta^2$, and vortices, which are
possible for $\delta>\pi/2$, are expected only to lower it. The values
$\bar\Upsilon=0.6243(15)$, $0.6257(25)$, and $0.6355(41)$ measured at
$\vsub{\delta}{c}$ on $16^2$, $32^2$, and $64^2$
lattices~\cite{Bietenholz:2013rd} then require $\kappa(0)\ge12.36(3)$,
$12.39(5)$, and $12.58(8)$, to be compared with our $12.46(7)$, $12.2(2)$,
and $12.4(3)$ on the same lattices. The value
$\vsub{\bar\Upsilon}{c}\simeq0.6365$ of the Berezinskii--Kosterlitz--Thouless
theory in infinite volume corresponds to $\kappa(0)\ge12.6$, so that our
estimate may be low by one or two percent; this does not affect
Eq.~\eqref{eq:bound}.

\begin{table}[t]
\centering
\caption{Stiffness $\kappa=\Reff^2\epsilon^2$ of the admissible lattice boson
as a function of $x=R^2\epsilon^2$, from the lowest momentum on a $32^2$
lattice. At $x=0$ lattices of size $16^2$ and $64^2$ give $12.46(7)$ and
$12.4(3)$. The same estimator gives $3.30(3)$ for the uniformly weighted
square-ice height model, for which $\kappa=\pi^2/3=3.290$ exactly.}
\label{tab:kappa}
\begin{tabular}{cccccccc}
\toprule
$x$&$-80$&$-40$&$-20$&$-10$&$-5$&$-2$&0\\
$\kappa$&3.8(2)&4.2(2)&6.0(2)&9.3(2)&10.9(2)&11.8(2)&12.2(2)\\
\midrule
$x$&1&2&5&10&20&40&\\
$\kappa$&12.9(2)&13.1(2)&14.0(2)&17.1(3)&22.9(4)&40.3(7)&\\
\bottomrule
\end{tabular}
\end{table}

The origin of the large value is simple. At $R^2=1/2$ the Gaussian link
variance is $\langle(D\phi)^2\rangle=\pi/R^2=2\pi$, which exceeds
$\epsilon^2<\pi^2/4$; that is, at the free-fermion radius the compact boson is
rough at the cutoff scale, and a smoothness condition that makes the winding
number well defined configuration by configuration favors a larger radius.
In the Villain form, on the other hand, the partition function factorizes
into Gaussian spin waves and a Coulomb gas of
vortices~\cite{Janke:1993va}; the flatness constraint removes the latter, so
that, in a fixed background gauge field, $R$ is not renormalized.

For the present purpose, what matters is that Theorem~\ref{thm:phase}
requires $\Reff^2=1/2$ at finite lattice spacing. With $\Reff^2\simeq5$ the
operator $\rme^{\rmi\phi/2}$ dressed with a unit magnetic charge, which
represents the fermion, has scaling dimension $\frac12(R^{-2}/4+R^2)\simeq2.5$
instead of $1/2$, and the winding sum \eqref{eq:toronZ} is dominated by a
single term (column $R^2=5.0$ of the table in Sect.~\ref{sec:Rdep}). Gauge invariance and the anomaly structure, which are
independent of $\Reff$, are not affected. For the evaluation of the phase at
finite lattice spacing, we therefore use the Villain
form~\cite{DeMarco:2023hoh,Berkowitz:2023pnz}, where the flatness of
$\ell_\alpha$ is imposed without bounding $D\phi_\alpha$ and, in a fixed
background gauge field, $R^2=1/2$ is imposed directly. (When the gauge field
is dynamical the radius is not protected by a symmetry at finite lattice
spacing and may receive a finite
renormalization~\cite{Berkowitz:2023pnz}; this concerns the bosonic lattice
gauge theory as a whole, not the comparison of weights in a given
background.) In the T-dual frame the target is $\Reff^2=2$, that is,
$\kappa=2\epsilon^2<\pi^2/2$, which is reached in the range of
Table~\ref{tab:kappa} only for $\epsilon$ close to $\pi/2$ and strongly
negative $x$.

The need for tuning is specific to the Abelian boson. Its radius is exactly
marginal, so the stiffness that the smoothness condition fixes at the cutoff
scale is also the infrared one. For the non-Abelian models of
Ref.~\cite{Onoda:2026nab} the situation is different. The coupling
$\lambda^2$ of the principal chiral model with a Wess--Zumino term at level
$k$ flows to the Wess--Zumino--Witten fixed point~\cite{Witten:1983ar}, and no
relevant or marginal operator is invariant under $G_L\times G_R$: the current
bilinear $J^a\bar J^a$ preserves only the diagonal subgroup, and at level one
the leading invariant scalar is $T\bar T$, of dimension
four~\cite{Knizhnik:1984nr}. A field that is smooth at the cutoff scale then
roughens along the flow, and a smoothness condition does not by itself exclude
the free-fermion point. The price is a crossover length $\xi$. For $G=SU(N)$
with the action
$(1/4\lambda^2)\int\rmd^2x\Tr\partial_\mu g\partial_\mu g^{-1}$, with the
trace in the fundamental representation, the fixed point is
$\lambda^2=2\pi/k$,\footnote{The value $\lambda^2=4\pi/k$ of
Ref.~\cite{Witten:1983ar} refers to $O(N)$ with the trace in the vector
representation. With the normalization used here, the Cartan torus of
$SU(2)_1$ is at the self-dual radius, as it must be.} and the flow from weak
coupling is, at one loop, $\rmd\lambda^{-2}/\rmd\ln L=-N/2\pi$ up to a factor
$1-(\lambda^2k/2\pi)^2$~\cite{Witten:1983ar}, so that
\begin{equation}
 \ln\frac{\xi}{a}\simeq\frac{2\pi}{N}
 \Bigl(\frac{1}{\lambda_0^2}-\frac{k}{2\pi}\Bigr),
\label{eq:xi}
\end{equation}
where $\lambda_0$ is the coupling at the cutoff scale. If the stiffness at
the cutoff scale exceeded the fixed-point value by a factor of ten, as in
Eq.~\eqref{eq:bound}, this would give, as a rough weak-coupling estimate,
$\ln(\xi/a)\simeq9k/N$, that is, $\xi/a$ of order $90$ for $SU(2)_1$ and
$20$ for $SU(3)_1$; the
fixed-point behavior is visible only for $L\gg\xi$. Whether a smoothness
condition on a non-Abelian field leads to a comparable ratio is not known.
An Abelian factor, such as the $U(1)$ in $U(M)_1$, is not
protected and must still be taken in the Villain form, unless it is embedded
in a larger simple group such as $Spin(2M)$ (Sect.~\ref{sec:concl}).

\section{The modulus: what is left to the continuum limit}
\label{sec:mod}
\subsection{The hybrid weight in closed form}
With the boson in the Villain form at $R^2=1/2$ and the spin structure fixed
as in Theorem~\ref{thm:phase}, Eqs.~\eqref{eq:hyb} and \eqref{eq:conjB}
become, for $Q=0$,
\begin{align}
 \Zhyb[U;s]&=A_a[U]\,\Phiref\bigl(h(U);s\bigr),
\label{eq:hybclosed}
 \\
 \Delta\Gamma_a[U;s]&=\mathrm{const}-c\,(F_{12},GF_{12})
 +\sum_\alpha\ln\bigl|F_{q_{R,\alpha}}(h)F_{q_{L,\alpha}}(h)\bigr|-\ln A_a[U].
\label{eq:DG}
\end{align}
In this sector the hybrid prescription is thus equivalent to multiplying the
lattice modulus by the exact continuum toron phase evaluated on the averaged
Polyakov-loop phases, and statement~(B) becomes a statement about the lattice
fermion modulus alone: its logarithm must reproduce the massless pole
$c\,(F_{12},GF_{12})$ with the exact coefficient, and the toron function,
up to local terms and vanishing corrections.

\subsection{Ginsparg--Wilson moduli on flat backgrounds}
A concrete and well-understood choice is
$A_a[U]=\prod_{\mathrm{Weyl}}(\det D[U^q])^{1/2}$ with a Ginsparg--Wilson
operator~\cite{Ginsparg:1981bj},
$D=1+D_K(D_K^\dagger D_K)^{-1/2}$~\cite{Neuberger:1997fp}; this is the modulus
of the chiral determinant in the constructions of
Refs.~\cite{Narayanan:1994gw,Luscher:1998du}. On a flat background the
operator is diagonal in momentum space and
\begin{equation}
 \ln A_a(h)=\frac12\sum_{q}\sum_{p}\ln\left[2\left(1+\frac{b(p)}{\sqrt{b(p)^2+\mathsf{s}(p)^2}}\right)\right],
 \qquad p_\mu=\frac{2\pi}{N_\mu}\left(n_\mu+\frac{1-s_\mu}{2}+qh_\mu\right),
\label{eq:GWmod}
\end{equation}
where $q$ runs over the Weyl fermions and $n_\mu=0$, \dots, $N_\mu-1$. For the
Wilson kernel, $b=m_0+\sum_\mu(1-\cos p_\mu)$ and
$\mathsf{s}^2=\sum_\mu\sin^2p_\mu$; for the kernel
$\gamma_5\vsub{D}{W}(2+\vsub{D}{W})^{-1}$ that arises from Shamir's domain-wall
fermion with infinite extent~\cite{Kikukawa:1999sy},
$b\to b(2+b)+\mathsf{s}^2$ and $\mathsf{s}\to2\mathsf{s}$. The zeros of
Eq.~\eqref{eq:GWmod} are at $p=0$, i.e.\ at exactly the points of
property~(c) of Sect.~\ref{sec:ref}.

Since $2(1+b/\sqrt{b^2+\mathsf{s}^2})=\mathsf{s}^2\times(\text{a smooth
positive function near }p=0)$ and the sum of a smooth periodic function over
the shifted momenta is independent of the shift up to exponentially small
terms, the $h$ dependence of $\ln A_a$ is, to all orders in $1/N$,
that of $\frac12\sum\ln\sum_\mu\sin^2p_\mu$ restricted to the neighborhood of
$p=0$. The leading term reproduces the continuum toron function, and the
first correction, which stems from
$\ln\mathsf{s}^2=\ln p^2-\sum_\mu p_\mu^4/3p^2+O(p^4)$, is of order $a^2$,
nonanalytic in $h$, and \textit{universal}: it is the same for every kernel of
this type. Table~\ref{tab:mod} confirms this: the deviations for the two
kernels agree to six (nine) significant digits at $N=32$ ($48$), and
$N^2\max_h|\Delta\Gamma_a(h)-\Delta\Gamma_a(0)|\to6.7$. On flat backgrounds
statement~(B) therefore holds with a remainder that is a nonlocal function of
the toron but vanishes as $a^2/L^2$, as expected for the effect of a
dimension-four operator in a massless theory.

\begin{table}[t]
\centering
\caption{Maximum over twelve random torons of the deviation from the continuum
for the 3-4-5-0 model on $N\times N$ lattices, $s=(0,0)$. Columns 2--4:
$|\Delta\Gamma_a(h)-\Delta\Gamma_a(0)|$ for the overlap modulus
\eqref{eq:GWmod} with the Wilson and Shamir kernels at $m_0=-1$ and for the
boundary-fermion modulus \eqref{eq:bfmod} with $m=-M=-1$. Columns 5--8: $|\arg(\Phi_\eta/\Phiref)|$ for
the phase of the lattice partition function of Sect.~\ref{sec:eta}, with and
without the curvature term $R_a$, for a smooth and a sharp interpolation in
the extra dimension (ramps of nine and three layers between flat regions of
$14$ layers). The bosonic phase of Theorem~\ref{thm:phase} has no deviation at
any $N$.}
\label{tab:mod}
\small
\setlength{\tabcolsep}{3.5pt}
\begin{tabular}{rccccccc}
\toprule
&\multicolumn{3}{c}{modulus}&\multicolumn{2}{c}{phase, with $R_a$}&\multicolumn{2}{c}{phase, without $R_a$}\\
\cmidrule(lr){2-4}\cmidrule(lr){5-6}\cmidrule(lr){7-8}
$N$&Wilson&Shamir&boundary&smooth&sharp&smooth&sharp\\
\midrule
 8&$1.07\times10^{-1}$&$8.92\times10^{-2}$&$4.88\times10^{-2}$&$3.1\times10^{-2}$&$1.9\times10^{-1}$&$7.7\times10^{-2}$&$2.8$\\
12&$4.84\times10^{-2}$&$4.70\times10^{-2}$&$4.55\times10^{-2}$&$1.5\times10^{-3}$&$6.5\times10^{-3}$&$5.1\times10^{-3}$&$2.5\times10^{-1}$\\
16&$2.70\times10^{-2}$&$2.69\times10^{-2}$&$2.69\times10^{-2}$&$2.7\times10^{-4}$&$4.3\times10^{-4}$&$3.3\times10^{-4}$&$1.0\times10^{-2}$\\
24&$1.18\times10^{-2}$&$1.18\times10^{-2}$&$1.18\times10^{-2}$&$1.3\times10^{-4}$&$1.3\times10^{-4}$&$1.3\times10^{-4}$&$1.7\times10^{-4}$\\
32&$6.59\times10^{-3}$&$6.59\times10^{-3}$&$6.59\times10^{-3}$&$7.1\times10^{-5}$&$7.1\times10^{-5}$&$7.1\times10^{-5}$&$7.1\times10^{-5}$\\
48&$2.92\times10^{-3}$&$2.92\times10^{-3}$&$2.92\times10^{-3}$&$3.2\times10^{-5}$&$3.2\times10^{-5}$&$3.2\times10^{-5}$&$3.2\times10^{-5}$\\
64&$1.64\times10^{-3}$&$1.64\times10^{-3}$&$1.64\times10^{-3}$&$1.8\times10^{-5}$&---&---&---\\
\bottomrule
\end{tabular}
\end{table}

\subsection{Non-flat backgrounds}
\label{sec:modnonflat}
For non-flat backgrounds we evaluated the overlap modulus numerically. With a
toron $h=(0.07,0.12)$ and a transverse plane wave,
$\omega(n)=0.25\cos[2\pi(n_1+n_2)/N+0.4]$, of fixed physical amplitude,
Eq.~\eqref{eq:DG} relative to the trivial background gives
\begin{center}
\begin{tabular}{cccccc}
\toprule
$N$&8&12&16&24&32\\
$\Delta\Gamma_a[U]-\Delta\Gamma_a[1]$&$-0.87$&$-0.57$&$-0.36$&$-0.17$&$-0.10$\\
$N^2\times{}$(same)&$-55$&$-83$&$-92$&$-100$&$-103$\\
\bottomrule
\end{tabular}
\end{center}
while the two terms being compared are of order $10$. The massless pole
therefore has the exact coefficient $c$, as it must for a Ginsparg--Wilson
operator, and the remainder scales as $a^2$. Besides local terms such as $a^2\sum_nF_{12}^2$ and the nonlocal part
discussed above, it contains a toron-field cross term that is absent in the
continuum ($+0.02$ at $N=32$); its origin is
explained in Sect.~\ref{sec:origin}.

\subsection{Zeros versus vortices}
\label{sec:zeros}
The factorization of the continuum weight \eqref{eq:Wref} implies that its
zeros lie at the toron values of property~(c) for \textit{every} $Q=0$
background. The bosonic weight \eqref{eq:thm2} inherits this exactly. A
lattice fermion determinant does not: the zeros of the modulus are
topologically protected by the winding of the associated chiral phase, but
on a non-flat lattice background nothing pins them to the continuum
positions. For a charge-one fermion with $s=(0,0)$ in a generic transverse
background (three plane waves of relative amplitudes $1$, $0.8$, $0.6$ and
overall amplitude $\varphi_0$) the zero of the overlap determinant, which sits
at $h_*=(\frac12,\frac12)$ in the continuum, is found at $h_*+\delta h$ with
\begin{center}
\begin{tabular}{ccccc}
\toprule
$N$&6&8&12&16\\
$|\delta h|$, $\varphi_0=0.3$&$2.3\times10^{-4}$&$7.8\times10^{-5}$&$1.4\times10^{-5}$&$3.9\times10^{-6}$\\
$|\delta h|$, $\varphi_0=0.6$&$1.3\times10^{-2}$&$2.8\times10^{-3}$&$4.9\times10^{-4}$&$1.3\times10^{-4}$\\
\bottomrule
\end{tabular}
\end{center}
The smallest singular value of the operator is $\lesssim10^{-11}$ at the
displaced point and nonzero at $h_*$. For this background the displacement
decreases roughly as $a^4$; in general it is of order $a^2$
[Eq.~\eqref{eq:dhpred}]. The determinant of the boundary-fermion operator
of Sect.~\ref{sec:eta} behaves in the same way (Sect.~\ref{sec:nonflat}).

This has a structural consequence for the hybrid weight. Near such a point
$A_a\propto|h-h_*-\delta h|$ while $\PhiB$ winds around $h_*$, so that
\begin{equation}
 \Zhyb\propto|h-h_*-\delta h|\,\rme^{\pm\rmi\arg(h-h_*)},\qquad
 \Delta\Gamma_a=\ln|h-h_*|-\ln|h-h_*-\delta h|+\text{regular}.
\label{eq:dipole}
\end{equation}
The hybrid weight thus has a zero without a winding, at $h_*+\delta h$, and a
winding without a zero, at $h_*$. The second feature cannot be cured, for a
reason that is topological and does not depend on the details of the model.

\begin{proposition}[Obstruction]
\label{prop:obs}
Let $\mathcal{B}$ be a ball in the space of gauge fields with center $U_*$,
$A\colon\mathcal{B}\to[0,\infty)$ a continuous function, and
$\Phi\colon\mathcal{B}\setminus V\to U(1)$ a continuous function defined
outside a closed set $V\ni U_*$ that does not contain a neighborhood of
$U_*$, such that $\Phi$ has no limit at $U_*$. Then $A\Phi$ extends
continuously to $U_*$ if and only if $A(U_*)=0$. If $A(U_*)>0$, then
$\rho\,\rme^{\rmi S}A\Phi$ has no limit at $U_*$ for any continuous functions
$\rho>0$ and real $S$ on $\mathcal{B}$. The hypothesis on $\Phi$ holds, in
particular, if every neighborhood of $U_*$ contains a loop in
$\mathcal{B}\setminus V$ along which $\Phi$ has a nonzero winding number.
\end{proposition}
\begin{proof}
If $A(U_*)=0$, then $|A\Phi|=A\to0$ at $U_*$ and the extension by zero is
continuous. Suppose that $A(U_*)>0$ and that $A\Phi\to w$ as $U\to U_*$ in
$\mathcal{B}\setminus V$. Then $|w|=A(U_*)$ and $\Phi=A\Phi/A\to w/A(U_*)$,
contrary to the hypothesis. Since $\rho\,\rme^{\rmi S}$ is continuous and
nonvanishing, $\rho\,\rme^{\rmi S}A\Phi$ has a limit at $U_*$ if and only if
$A\Phi$ has one. Finally, if $\Phi\to\varphi$ at $U_*$, then in some
neighborhood of $U_*$ the values of $\Phi$ lie in the open half of the unit
circle centered at $\varphi$, and the winding number of $\Phi$ vanishes along
every loop in that neighborhood.
\end{proof}
The proposition covers vortices, and also points at which the phase has no
limit without winding, such as the $16$ zeros of the spin-summed weight of
Sect.~\ref{sec:spin}.

Applied to $A=A_a$ and $\Phi=\PhiB$, whose vortices are the zeros of
$\Wref$, Proposition~\ref{prop:obs} states that \textit{the hybrid weight
\eqref{eq:hyb} is a continuous function of the gauge field if and only if
every vortex of the bosonic phase is a zero of the lattice modulus}. On flat
backgrounds this is the case [Eq.~\eqref{eq:GWmod}]. On non-flat backgrounds
the data above show that it is not: at finite lattice spacing $\Zhyb$ is
discontinuous at $h_*$; its limit there depends on the direction of approach,
the limits differing by an absolute amount of order $|\delta h|$, and
$\Delta\Gamma_a$ has a logarithmic dipole singularity. The hybrid weight is thus
not the determinant of a smoothly varying operator, and $\Delta\Gamma_a$ is not
uniformly bounded, let alone a local counterterm plus a uniformly small
remainder. Moreover, since a local counterterm is a continuous function of the
link variables, neither a real nor an imaginary one removes the
discontinuity; what would be required is a factor that vanishes on the
vortices of $\PhiB$ and is singular on the zeros of $A_a$, i.e.\ a ratio of
determinants, which is not local. Readings~(B1) and~(B2) of statement~(B)
therefore fail at every finite lattice spacing. The evidence that the zero is displaced is
numerical (the tables above), whereas the implication is exact. A determinant
in which modulus and phase come from the same operator does not have this
defect (Sect.~\ref{sec:nonflat}), nor does the weight of the constructions
with continuum fermions, which is a section of the determinant line and
continuous through its zeros~\cite{Hsu:2026sm}. The theorem of
Ref.~\cite{Liu:2026mat} does not apply here, because the Dirac operator has
no gap at the zero.

Reading~(B3) is different. Let $\tilde A_a$ and $\vsub{\tilde Z}{hyb}=\tilde
A_a\PhiB$ denote the modulus and the hybrid weight after the local real
counterterms and the normalization have been fixed. Since $\PhiB=\Phiref$
exactly (Theorem~\ref{thm:phase}),
\begin{equation}
 \bigl|\vsub{\tilde Z}{hyb}[U]-\Wref[U]\bigr|=\bigl|\tilde A_a[U]-|\Wref[U]|\bigr|
 \le\bigl|\tilde W_a[U]-\Wref[U]\bigr|
\label{eq:supnorm}
\end{equation}
for any fermionic lattice weight $\tilde W_a$ with $|\tilde W_a|=\tilde A_a$
(at the zeros of $\Wref$, where $\PhiB$ is not defined, the equality holds
for any choice of the phase), for instance the lattice partition function of Sect.~\ref{sec:eta}, whose
modulus coincides with the overlap modulus (Sect.~\ref{sec:etamod}). The
inequality is the reverse triangle inequality. In the supremum norm the hybrid
weight is therefore never farther from the continuum weight than the fermionic
weight from which it borrows its modulus, and (B3) holds if and only if the
modulus converges uniformly. The numerical results of
Sects.~\ref{sec:mod} and~\ref{sec:eta} are consistent with convergence of the
weight, $\tilde W_a-\Wref=O(a^2)$, uniformly in the toron and including the
neighborhoods of the displaced zeros, on each of the smooth backgrounds that
we examined; they consist of evaluations at finitely many torons and of the
measured displacement of the zeros, which is itself of order $a^2$
(Sect.~\ref{sec:origin}), not of a uniform bound. To the same extent
$\vsub{\tilde Z}{hyb}$ converges to $\Wref$ at the same rate, although $\vsub{\tilde Z}{hyb}$ is
discontinuous at every finite $a$ and although $\Delta\Gamma_a$, which is the
logarithm of the ratio of two functions that vanish at different points, does
not converge uniformly. For the local model $\Wref=z$, $\tilde A_a=|z-\delta|$,
Eq.~\eqref{eq:supnorm} reads $||z-\delta|-|z||\le|\delta|$, whereas
$\Delta\Gamma_a=\ln|z|-\ln|z-\delta|$ is unbounded. These observations concern
a family of backgrounds; they do not prove uniform convergence over a space of
gauge fields.

Several notions of convergence must therefore be kept apart, as follows:
\begin{itemize}
\item[(a)] \textit{The weight.} For the hybrid weight it reduces to the
convergence of the modulus by Eq.~\eqref{eq:supnorm}, and the numerical
results are consistent with it at order $a^2$ on the backgrounds examined.
\item[(b)] \textit{The effective action $\Delta\Gamma_a$.} It does not
converge uniformly near the zeros.
\item[(c)] \textit{The phase of a lattice fermion weight.} It does not
converge uniformly either, since its vortices are displaced: with
$\Phi_a(z)=(z-\delta)/|z-\delta|$ and $\Phi_0(z)=z/|z|$ the two phases differ
by $\pi$ at $z=\delta/2$, however small $\delta$ is. The phase converges away
from the zeros, or in an averaged sense.
\item[(d)] \textit{The phase on an ensemble.} Its median deviation decreases
as $a^2$ at fixed physical volume on the Gaussian ensembles of
Sect.~\ref{sec:roughnum}, whereas its root-mean-square deviation is dominated
by the few torons that come close to a vortex; this is a numerical result.
\item[(e)] \textit{Expectation values} of the chiral gauge theory: their
convergence has not been established. It does not require uniform
convergence of the weight; for bounded observables, convergence in $L^1$ with
respect to the gauge-field measure, together with a normalized partition
function that stays away from zero, would suffice.
\end{itemize}
The bosonic phase is exact in all of these senses.

The defect is thus a defect of the finite-spacing weight, not of its
continuum limit. It matters wherever the lattice weight is used at finite $a$
as more than an approximation to its limit: for the locality of the effective
action $\Delta\Gamma_a$, for the analytic structure near the zeros, and for
properties such as reflection positivity that are stated at finite spacing.
That expectation values converge as well would require control of the modulus
over the gauge fields that contribute to the functional integral, including
rough ones, at least in the $L^1$ sense of item~(e), whereas the data above
are for smooth backgrounds of fixed physical amplitude.
On rough fields the hybrid weight is limited by its modulus: when a plaquette
of the links $U^q$ of some flavor leaves the principal branch, the index of
the lattice Dirac operator of that flavor can be nonzero, and $A_a$ then
vanishes although $\PhiB$ is regular (Sect.~\ref{sec:roughnum}). The
robustness established in Sect.~\ref{sec:rough} is a property of the bosonic
phase and of the bosonic theory, not of the hybrid.

\section{Benchmark: the lattice $\eta$ phase of boundary fermions}
\label{sec:eta}
The bosonic phase is exact on every gauge field of the $Q=0$ sector and
therefore provides a benchmark for a lattice $\eta$ phase.
Reference~\cite{Yonekura:2026sec} leaves the numerical study of the phase of
its lattice partition function to future work. This section provides it: on
flat backgrounds (Sects.~\ref{sec:etaop}--\ref{sec:etamod}), on smooth
non-flat backgrounds (Sects.~\ref{sec:nonflat} and \ref{sec:origin}), and on
ensembles of rough gauge fields (Sect.~\ref{sec:roughnum}). The results are
summarized in Table~\ref{tab:etasum}.

\begin{table}[t]
\centering
\caption{The lattice $\eta$ phase of boundary fermions, that is, the phase
of the lattice partition function \eqref{eq:Zlat}, measured against the
exact bosonic phase ($Q=0$; 3-4-5-0 model unless stated otherwise). Here $N$
is the linear size of the lattice, $e$ the gauge coupling, and $q_{\max}$ the
largest charge. All entries are numerical results for the backgrounds and
ensembles described in the text. The bosonic phase is exact in all cases.}
\label{tab:etasum}
\small
\begin{tabular}{>{\raggedright\arraybackslash}p{0.25\textwidth}>{\raggedright\arraybackslash}p{0.50\textwidth}>{\raggedright\arraybackslash}p{0.16\textwidth}}
\toprule
background&result&where\\
\midrule
torons (flat)&phase: deviation $0.0728\,N^{-2}$ (maximum over twelve
torons), without counterterms; independent of the bulk profile and of the
masses&Eq.~\eqref{eq:etaerr}\\ \addlinespace[3pt]
&modulus with the denominator $|\det\hat K_m|^{1/2}$: equal to the overlap
modulus up to terms exponentially small in $N$&Sect.~\ref{sec:etamod}\\ \addlinespace[8pt]
smooth, non-flat&zeros of $\det K_m$: displaced from the vortices of $\PhiB$
by order $a^2$, at third order in the field&Eq.~\eqref{eq:dhpred}\\ \addlinespace[3pt]
&phase and modulus: cross term of order $a^2$ between the toron and the
transverse field, given by a shift $\delta\tau$ of the complex
structure&Eq.~\eqref{eq:dtau}\\ \addlinespace[3pt]
&both from the term $\bar\Pi^3$ of the lattice Weyl
operator&Sect.~\ref{sec:origin}\\ \addlinespace[8pt]
Gaussian ensembles (3-4-5-0 and 5-12-13-0),
$(q_{\max}ea)^2\lesssim0.1$&median of the deviation induced by the
transverse field $\simeq0.025\,(q_{\max}ea)^2$, of order $a^2$ at fixed
physical volume; root-mean-square value larger, from torons near
vortices&Eq.~\eqref{eq:rmsd}\\ \addlinespace[3pt]
\quad $0.3\lesssim(q_{\max}ea)^2\lesssim1$&grows faster, as plaquette angles
of charge $q_{\max}$ approach $\pi$&Sect.~\ref{sec:roughnum}\\ \addlinespace[3pt]
\quad $(q_{\max}ea)^2\gtrsim1$&of order one; depends on the bulk extension;
nonzero index of the Hermitian Wilson operator&Sect.~\ref{sec:roughnum}\\ \addlinespace[8pt]
$\bbZ_q$ strings&determined by the bulk field once
$|q_{\max}F_{12}|>\pi$&Eq.~\eqref{eq:dstring}\\
\bottomrule
\end{tabular}
\end{table}

\subsection{Operator and background}
\label{sec:etaop}
We use the lattice operator of Ref.~\cite{Yonekura:2026sec} on
$\{0,1,\dots,n\}\times\Lambda$, where $\Lambda$ is the $N_1\times N_2$ torus,
with two-component spinors, $\gamma^\tau=\sigma_3$, and $\gamma^i=\sigma_i$
($i=1$, $2$). In lattice units, for a mass $\mu$ and a regulator mass $M>0$,
\begin{equation}
 K_\mu=\Delta+R_a+(M-\mu)\sum_\nu\gamma^\nu\nabla_\nu+\mu M,\qquad
 R_a=-\sum_{\nu<\lambda}\gamma^\nu\gamma^\lambda[\nabla_\nu,\nabla_\lambda],
\label{eq:bf}
\end{equation}
where $\Delta\ge0$ is the covariant lattice Laplacian and $\nabla_\nu$ the
centered covariant difference. Equivalently, $K_\mu=(M-\mu)\vsub{D}{W}+R_a$ with
a Wilson Dirac operator $\vsub{D}{W}$ of Wilson parameter $r=2/(M-\mu)$ and
mass $m_0=\mu M/(M-\mu)$. The partition function is
\begin{equation}
 Z=\frac{\det K_m}{\det K_M},\qquad m<0<M,
\label{eq:Zlat}
\end{equation}
and since $\det K_M>0$ its phase is that of $\det K_m$. Among the
discretizations of the boundary condition considered in
Ref.~\cite{Yonekura:2026sec} we take the one for which the field vanishes on
the layers $t=0$ and $t=n$, so that the independent variables live on
$t=1$, \dots, $n-1$. Unless stated otherwise $m=-M=-1$. Then $r=1$,
$m_0=-1/2$, and $K_m$ is twice the Wilson Dirac operator on the open slab,
that is, the boundary-fermion operator of Ref.~\cite{Shamir:1993zy}, plus the
curvature term $R_a$; each of the two walls carries one Weyl fermion.

The toron is switched off across the bulk,
\begin{equation}
 U_i(x,t)=\exp\bigl[2\pi\rmi\,qh_if(t)/N_i\bigr],\qquad U_\tau=1,
\label{eq:profile}
\end{equation}
with $f=0$ near $t=0$, $f=1$ near $t=n$, and a linear ramp in between, so
that the wall at $t=n$ carries the Weyl fermion in the toron $h$ and the wall
at $t=0$ a decoupled fermion in the trivial background. In two-dimensional
momentum space the determinant factorizes into $N_1N_2$ determinants of size
$2(n-1)$. For the links \eqref{eq:profile}, $[\nabla_1,\nabla_2]=0$ and
\begin{equation}
 [\nabla_\tau,\nabla_i]\psi(t)=\frac{\rmi}{2}\bigl\{[\mathsf{s}_i(t+1)-\mathsf{s}_i(t)]\psi(t+1)
 +[\mathsf{s}_i(t)-\mathsf{s}_i(t-1)]\psi(t-1)\bigr\},
\label{eq:Ra}
\end{equation}
where $\mathsf{s}_i(t)=\sin[p_i+2\pi qh_if(t)/N_i]$,
so that the curvature term acts only in the ramp. The Weyl fermion of the
opposite chirality is obtained with $\gamma^\tau\to-\gamma^\tau$, for which
$Z'[h]=\overline{Z[-h]}$. Because the profile \eqref{eq:profile} is a straight
line in toron space, the Chern--Simons term vanishes identically and each
fermion can be examined separately.

We checked the implementation against exact statements of
Ref.~\cite{Yonekura:2026sec}: at the corners of the Brillouin zone the
determinant obeys the three-term recurrence of its Sect.~5.6; $K_M$ is
Hermitian with spectrum above $M^2$; $Z$ is real for $t$-independent links;
and $Z[U^R]=\overline{Z[U]}$ under the reflection $t\to n-t$. All hold to
machine precision.

\subsection{Phase}
\label{sec:etaphase}
\begin{figure}[t]
\centering
\includegraphics[width=0.66\textwidth]{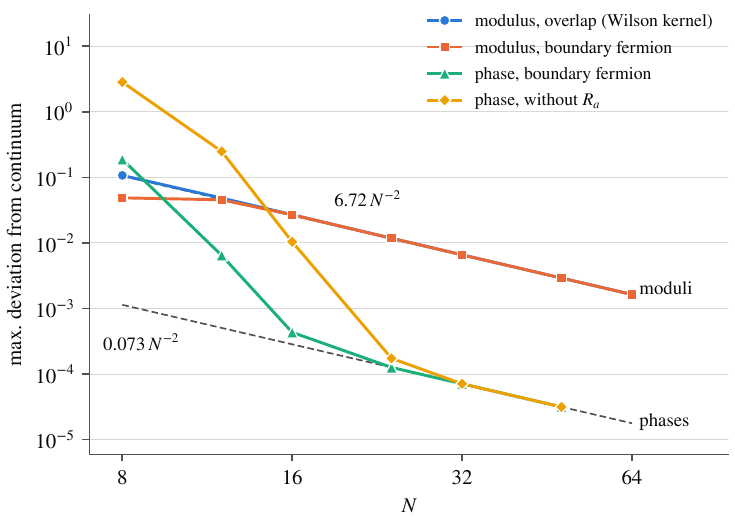}
\caption{Maximum deviation from the continuum over twelve random torons for
the 3-4-5-0 model on $N\times N$ lattices (Table~\ref{tab:mod}): moduli of
overlap and boundary fermions, and phase of the lattice boundary-fermion
partition function for the sharp interpolation, with and without the
curvature term $R_a$. Dashed lines are $\propto N^{-2}$. The phase of the
bosonic partition function of Theorem~\ref{thm:phase} is exact and cannot be
shown on this scale.}
\label{fig:conv}
\end{figure}

For a single Weyl fermion ($\gamma^\tau=-\sigma_3$) the phase of $Z(h)/Z(0)$
converges to that of $\rme^{\rmi\pi q^2h_1h_2}F_q(h)/F_q(0)$, the chiral
partition function in the gauge that is symmetric between the two cycles
(a single-charge factor of this form is also the reference in
Ref.~\cite{Misumi:2026num}); e.g.\ for $q=3$, $h=(0.13,0.21)$, and
$s=(0,0)$, the lattice values $1.27363$, $1.27711$, and $1.27715$ at
$N=8$, $16$, and $32$ approach $1.27716$. For the 3-4-5-0 content the extra factors
cancel and the phase $\Phi_\eta$ of the lattice partition function converges
to $\Phiref$ (Table~\ref{tab:mod} and Fig.~\ref{fig:conv}):
\begin{equation}
 \max_{h\in\mathcal{H}}\bigl|\arg(\Phi_\eta/\Phiref)\bigr|\simeq0.0728\,N^{-2}
\label{eq:etaerr}
\end{equation}
for $N\ge24$, where $\mathcal{H}$ is the sample of twelve random torons (not
the whole toron torus), without any counterterm, in accordance with the power counting
of Ref.~\cite{Yonekura:2026sec}, and independently of the profile $f$, as it
should be for an anomaly-free theory.

The coefficient in Eq.~\eqref{eq:etaerr} does not depend on the masses
either. For $(m,M)=(-\frac12,\frac32)$, where $r=1$, and for
$(m,M)=(-\frac12,\frac12)$, where $r=2$, we find $N^2$ times the deviation
equal to $0.0728$ at $N=48$, and the Wilson Dirac operator with $r=1$ and
$m_0=-1$ without the curvature term gives the same value. Like the
coefficient $6.7$ of the modulus (Sect.~\ref{sec:mod}), it appears to be a
property of the boundary fermion and not of the bulk. What depends on the
masses is the thickness of the flat regions that is required. At vanishing
momentum the boundary mode decays into the bulk as $y^{\,n-t}$ with
$y=\frac12$, $\frac58$, and $\frac23$ for the three choices of masses, and
when its tail reaches the ramp the phase stops converging at a level that
decreases exponentially with the thickness: $1.4\times10^{-3}$ and
$9\times10^{-3}$ for the last two choices with eight flat layers on each side,
and no visible effect with $20$ layers.

The curvature term matters on coarse lattices. With the sharp profile the
plaquette angles $2\pi qh_if'(t)/N_i$ in the bulk are of order one at $N=8$.
Without $R_a$ the phase is then off by $O(1)$, and the deviation is still
$0.25$ at $N=12$ and $1.0\times10^{-2}$ at $N=16$; with $R_a$ it is $0.19$,
$6.5\times10^{-3}$, and $4.3\times10^{-4}$ (Table~\ref{tab:mod}). For the
smooth profile the gain is a factor of about three at $N\le12$, and for
$N\ge32$ the two operators agree. This is consistent with the role of $R_a$ in
Ref.~\cite{Yonekura:2026sec}: it is the term that makes $K_\mu$ the product of
two first-order operators in the continuum. Smoothness of the
higher-dimensional field is still needed for a small error, which is the
admissibility issue in its simplest form, but the second-order operator is
considerably more tolerant than the Wilson Dirac operator alone.

\subsection{Modulus}
\label{sec:etamod}
The modulus of Eq.~\eqref{eq:Zlat} contains real local terms of the bulk. In
three dimensions, power counting~\cite{Yonekura:2026sec} allows a vacuum
energy and, with a coefficient of order $a$, the term $\int F^2$. For the
links \eqref{eq:profile} the lattice sum of $F^2$ is proportional to
$h^2/\ell$, where $\ell$ is the number of layers of the ramp, so that this
term stays finite for fixed $\ell$ and is of order $a$ only if
$\ell\propto N$. Indeed, $\ln|Z(h)/Z(0)|$ differs from
$\ln|\Wref(h)/\Wref(0)|$ by up to $12$ ($36$) for $\ell=9$ ($3$) at $N=32$,
and by $147/N$ for $\ell=3N/4$. Reference~\cite{Yonekura:2026sec} shows that
the real local terms cancel exactly if the denominator is replaced with
$|\det\hat K_m|^{1/2}$, where $\hat K_m$ is the operator on the lattice
without boundary that is obtained by joining the slab to its mirror image
along both boundary layers (see also Ref.~\cite{Kikukawa:2001mw}). With
\begin{equation}
 A_a(h)\equiv\frac{|\det K_m(h)|}{|\det\hat K_m(h)|^{1/2}},
\label{eq:bfmod}
\end{equation}
the deviation from the continuum is independent of the profile and, for
$N\ge16$, equal to that of the overlap moduli (Table~\ref{tab:mod}). More
precisely, $A_a$ agrees with the overlap modulus \eqref{eq:GWmod} for the
kernel $\gamma_5\vsub{D}{W}(2+\vsub{D}{W})^{-1}$ with $m_0=-1/2$, as expected from
Ref.~\cite{Kikukawa:1999sy}, up to the factor
$\exp\{-\frac12[\mathcal{E}(h)-\mathcal{E}(0)]\}$, where $\mathcal{E}(h)$ is
$\ln\det K_m$ per layer for the bulk in the constant toron $h$: the
doubled lattice contains each boundary layer once, that is, half a layer per
copy of the slab. This term depends on $h$ only through fermions that wind
around the torus and is exponentially small in $N$ ($2.8\times10^{-2}$,
$1.3\times10^{-3}$, $6.6\times10^{-5}$, and $2.0\times10^{-7}$ at
$N=8$, $12$, $16$, and $24$); when it is taken into account the two moduli agree to
$2\times10^{-5}$ at $N=8$ and $6\times10^{-9}$ at $N=24$.

On flat backgrounds, then, the lattice $\eta$ phase is not in trouble: it
converges at the same rate as the modulus, with a hundred times smaller
coefficient, as soon as the higher-dimensional field is reasonably smooth.
What the bosonic phase offers in this sector is exactness, independence of any
bulk extension, and insensitivity to the roughness of the two-dimensional
gauge field. The scope of Eq.~\eqref{eq:etaerr} should be kept in mind: it is
a numerical result for flat two-dimensional backgrounds, twelve random torons,
and one family of bulk extensions, not a proof of uniform convergence. (The
toron $h=(0.07,0.12)$ used below, which is not among the twelve, gives
$0.124\,N^{-2}$.)

\subsection{Non-flat backgrounds}
\label{sec:nonflat}
Torons do not test what the bosonic phase is free of, namely a dependence of
the phase on the two-dimensional gauge field beyond its holonomies. We therefore evaluated the determinant of the operator
\eqref{eq:bf} in position space for links
$U_i(x,t)=\exp[\rmi qf(t)A_i(x)]$, where
$A_\mu=2\pi h_\mu/N+\epsilon_{\mu\nu}\Delta^*_\nu\omega$ is a toron plus a
transverse field (Appendix~\ref{app:num}). In the continuum the reference
phase of such a background is still $\Phiref(h;s)$ [Eq.~\eqref{eq:Wref}],
and the bosonic phase coincides with it by Theorem~\ref{thm:phase}. The exact
properties listed in Sect.~\ref{sec:etaop} hold on these backgrounds as well,
and on torons the position-space and momentum-space results agree to
$10^{-13}$.

\textit{Zeros.} For a charge-one fermion with $s=(0,0)$ in the transverse
background of Sect.~\ref{sec:zeros}, the zero of $\det K_m$ near the vortex
$h_*=(\frac12,\frac12)$ of the bosonic phase is found at $h_*+\delta h$ with
\begin{center}
\begin{tabular}{cccccc}
\toprule
$N$&6&8&12&16&24\\
$|\delta h|$, $\varphi_0=0.3$&$1.4\times10^{-4}$&$6.0\times10^{-5}$&$1.2\times10^{-5}$&$3.6\times10^{-6}$&$6.9\times10^{-7}$\\
$|\delta h|$, $\varphi_0=0.6$&$1.1\times10^{-2}$&$2.1\times10^{-3}$&$3.9\times10^{-4}$&$1.2\times10^{-4}$&$2.2\times10^{-5}$\\
\bottomrule
\end{tabular}
\end{center}
For $\varphi_0=0$ the zero is at $h_*$ to $10^{-11}$. The displacement is of
the same size as for the overlap operator (Sect.~\ref{sec:zeros}) and scales
as $a^4$: $N^4|\delta h|=0.24$, $0.24$, and $0.23$ at $N=12$, $16$, and $24$ for
$\varphi_0=0.3$, and $8.0$, $7.8$, and $7.4$ for $\varphi_0=0.6$. It grows
by $2^5$ when the amplitude is doubled. Both features are special to this
background, whose three wave vectors first add up to zero at fifth order: in
general the displacement is of third order in the field and of order $a^2$
(Sect.~\ref{sec:origin}). The phase of $\det K_m$ winds once
around $h_*+\delta h$ and not at all around $h_*$ (checked on circles of
radius $0.3|\delta h|$ for $N\le12$). Without the curvature term the zero
coincides, to $4\times10^{-7}$ at $N=6$ and $2\times10^{-10}$ at $N=16$, with that of the
overlap operator with the kernel $\gamma_5\vsub{D}{W}(2+\vsub{D}{W})^{-1}$ at
$m_0=-1/2$ in the same background, as it must for a slab of sufficient
thickness, and it is displaced by a similar amount ($2.2\times10^{-6}$ at
$N=16$ for $\varphi_0=0.3$).

The weight defined by $\det K_m$ is thus continuous: its modulus vanishes
where its phase winds. But this point is not the vortex of the bosonic
phase. A hybrid of $|\det K_m|$ with $\PhiB$ is discontinuous by
Proposition~\ref{prop:obs}, exactly as for the overlap modulus, and the two
complete weights, $\ZB^{[s]}$ and the lattice partition function
\eqref{eq:Zlat}, are regularizations whose zeros differ by an amount that
vanishes in the continuum limit, in general as $a^2$.

\textit{Phase.} For the 3-4-5-0 content we take the background of
Sect.~\ref{sec:modnonflat}, the toron $h=(0.07,0.12)$ plus a transverse plane wave
of fixed physical amplitude; the flux density of the charge-five field
reaches $qF_{12}L^2/2\pi\simeq16$. The phase of the lattice partition
function, normalized at the trivial background, deviates from $\Phiref(h)$ by
\begin{center}
\begin{tabular}{cccccc}
\toprule
$N$&8&12&16&24&32\\
$\arg(\Phi_\eta/\Phiref)$&$-0.38$&$-0.136$&$-0.069$&$-0.028$&$-0.0154$\\
$N^2\times{}$(same)&$-25$&$-19.6$&$-17.6$&$-16.2$&$-15.7$\\
\bottomrule
\end{tabular}
\end{center}
whereas the toron alone gives $+0.124\,N^{-2}$. The phase therefore converges
as $a^2$ on this non-flat background too, but with a coefficient that is two
orders of magnitude larger than on torons. The deviation is a cross term
between the toron and the transverse field: for the plane wave alone the
partition function is real and, for $N\ge12$, positive, and the deviation is
nearly quadratic in the amplitude of the wave ($-0.027$ at $N=12$ for half
the amplitude). It is not an effect of the bulk extension: at $N=12$ the
values for ramps of $3$, $9$, $18$, and $36$ layers are $-0.1368$,
$-0.1364$, $-0.1364$, and $-0.1364$. Nor is it reduced by the curvature term
($-0.121$ without $R_a$ at $N=12$). It is the counterpart in the phase of the
cross term in the modulus noted in Sect.~\ref{sec:modnonflat}, and like the
latter it is a lattice artifact of the boundary fermion: in the continuum
the transverse field drops out of the phase altogether. Its form is derived
in Sect.~\ref{sec:origin}.

\textit{A rough field.} Finally we replaced the plane wave by a random
transverse field (independent Gaussian values of $\omega$ on the sites),
scaled to a prescribed maximal plaquette angle of the charge-five links,
$\max|5F|$, on top of the same toron:
\begin{center}
\setlength{\tabcolsep}{4.5pt}
\begin{tabular}{ccccccc}
\toprule
$\max|5F|$&0.1&0.3&0.6&1.2&2.0&3.0\\
$N=12$&$8.1\times10^{-4}$&$7.3\times10^{-4}$&$5.3\times10^{-4}$&$1.3\times10^{-4}$&$3.5\times10^{-3}$&$8.2\times10^{-2}$\\
$N=16$&$4.8\times10^{-4}$&$4.8\times10^{-4}$&$4.5\times10^{-4}$&$4.4\times10^{-5}$&$-3.0\times10^{-3}$&$-2.6\times10^{-2}$\\
\bottomrule
\end{tabular}
\end{center}
(the entries are $\arg(\Phi_\eta/\PhiB)$; the toron alone gives
$8.2\times10^{-4}$ and $4.8\times10^{-4}$). Up to plaquette angles of order
one the two phases agree to better than $10^{-3}$, and the difference grows
rapidly as the plaquette angle approaches $\pi$, where the field ceases to be
admissible. Without the curvature term the difference is ten times larger at
$\max|5F|=1.2$ and about $1.4$ times larger at $\max|5F|=3$. A
short-wavelength field of a given plaquette angle is
thus far less harmful than the long-wavelength field of the preceding
paragraph, whose plaquette angles are smaller ($0.67$ and $0.38$ at
$N=12$ and $16$) but whose gauge potential is large. In all these cases the
bosonic phase is exactly $\Phiref(h)$. Ensembles of rough fields are studied
systematically in Sect.~\ref{sec:roughnum}.

\subsection{Origin of the artifacts of order $a^2$}
\label{sec:origin}
The effects of order $a^2$ found in this section and in Sect.~\ref{sec:mod}
have a common origin, which also fixes their coefficients. The covariant
centered difference is $\nabla_\mu=(\rmi/a)\sin(a\Pi_\mu)$, where
$\rme^{\rmi a\Pi_\mu}$ is the covariant shift and $\Pi_\mu\to-\rmi D_\mu$ in
the continuum limit. At low momenta a lattice Weyl operator in which the
gauge field enters through $\nabla_\mu$ therefore has the form
\begin{equation}
 D=\Pi-\frac{a^2}{24}\,\bar\Pi^3+\dotsb,\qquad
 \Pi\equiv\Pi_1+\rmi\Pi_2,\quad\bar\Pi\equiv\Pi_1-\rmi\Pi_2,
\label{eq:Dlow}
\end{equation}
where the omitted terms of order $a^2$ are either invariant under rotations,
like $\Pi^2\bar\Pi$, or proportional to $F_{12}$; they do not contribute to
the effects discussed below. The Wilson term and the kernel of the overlap
operator change only the invariant terms. The classification of the terms of
order $a^2$ and the argument that only $\bar\Pi^3$ contributes are given in
Appendix~\ref{app:a2}; it is a low-momentum argument, not a complete
derivation for each lattice operator, and the test with an improved
derivative described there checks it directly.

On a background with $Q=0$, $A_\mu=2\pi h_\mu/L_\mu+A^T_\mu$ with
$A^T_\mu=\epsilon_{\mu\nu}\partial_\nu\omega$, the transverse field is removed
from $\Pi$ by a complexified gauge transformation,
$\Pi=\rme^{-q\omega}\Pi^{(h)}\rme^{q\omega}$, where $\Pi^{(h)}$ contains the
toron only, whereas
$\bar\Pi=\rme^{q\omega}\bar\Pi^{(h)}\rme^{-q\omega}$. Hence
\begin{equation}
 \rme^{q\omega}D\,\rme^{-q\omega}
 =\Pi^{(h)}-\frac{a^2}{24}\bigl(\bar\Pi^{(h)}+2q\bar{\mathcal{A}}\bigr)^3+\dotsb,
 \qquad\bar{\mathcal{A}}\equiv A^T_1-\rmi A^T_2,
\label{eq:Dsim}
\end{equation}
and, to first order in $a^2$, the transverse field changes $\ln\det D$ by
$-(a^2/24)\Tr\{[\Pi^{(h)}]^{-1}[(\bar\Pi^{(h)}+2q\bar{\mathcal{A}})^3-(\bar\Pi^{(h)})^3]\}$,
in addition to the factor $\exp\{-c\,(F_{12},GF_{12})\}$ that comes from the
Jacobian as in the continuum. Since $\bar{\mathcal{A}}$ has no constant mode,
the terms linear in it drop out of the trace, and exactly two effects remain
besides the artifact on torons, $-(a^2/24)\Tr\{[\Pi^{(h)}]^{-1}(\bar\Pi^{(h)})^3\}$,
which underlies the coefficients $6.7$ and $0.0728$ of
Sect.~\ref{sec:mod} and Eq.~\eqref{eq:etaerr} (with the improved derivative
of Appendix~\ref{app:a2} the toron artifact of the overlap modulus
disappears):
\begin{itemize}
\item \textit{Second order.} The term
$-\frac12a^2q^2\langle\bar{\mathcal{A}}^2\rangle\Tr\{[\Pi^{(h)}]^{-1}\bar\Pi^{(h)}\}$,
where $\langle\cdot\rangle$ is the average over the torus, is the response to
$\Pi\to\Pi+\mu\bar\Pi$ with
$\mu=-\frac12a^2q^2\langle\bar{\mathcal{A}}^2\rangle$, that is, to a change of
the complex structure of the torus. (For the Weyl operator of the other
chirality $\Pi$ and $\bar\Pi$ are interchanged.) In the conventions of
Sect.~\ref{sec:ref}, with
$F_q(h;\tau)\equiv\sum_{n\in\bbZ+s_1/2}\exp[\rmi\pi\tau(n+qh_1)^2+\rmi\pi s_2n+2\pi\rmi qh_2n]$
and $\tau=\rmi t$, a fermion of charge $q$ of either chirality sees
\begin{equation}
 \tau\to\tau+q^2\delta\tau,\qquad
 \delta\tau=-\rmi\,\tau_2\,a^2\bigl\langle(A^T_1+\rmi A^T_2)^2\bigr\rangle,
\label{eq:dtau}
\end{equation}
where $\tau_2=\im\tau$: right-movers contribute
$F_q(h;\tau+q^2\delta\tau)$ and left-movers the complex conjugate of the same
function.
\item \textit{Third order.} The term
$-\frac13a^2q^3\langle\bar{\mathcal{A}}^3\rangle\Tr\{[\Pi^{(h)}]^{-1}\}$
is the response to a constant shift of $\Pi$, that is, to a complex shift of
the toron. The zeros of the determinant move by
\begin{equation}
 \delta h_1+\frac{\rmi}{t}\,\delta h_2
 =\frac{a^2L_1}{6\pi}\,q^2\bigl\langle(A^T_1-\rmi A^T_2)^3\bigr\rangle,
\label{eq:dhpred}
\end{equation}
for both chiralities. Since $[\Pi^{(h)}]^{-1}$ does not exist at a zero, this
displacement is derived by perturbation theory for the zero mode
(Appendix~\ref{app:a2}).
\end{itemize}
There are no terms of higher order in the field at this order in $a$.

Both predictions agree with the numerical results. For a plane wave
$\omega=\varphi_0\cos[2\pi(k_1x_1/L_1+k_2x_2/L_2)+\text{const}]$,
Eq.~\eqref{eq:dtau} gives
$\delta\tau=2\pi^2\rmi\,t\,\varphi_0^2(k_1+\rmi k_2/t)^2(a/L_1)^2$ and no
displacement of the zeros. The part of the phase of the lattice partition
function \eqref{eq:Zlat} that depends on both $h$ and $\omega$,
$\mathcal{C}(h)\equiv\arg\{Z(h,\omega)Z(0,0)/[Z(h,0)Z(0,\omega)]\}$ for the
3-4-5-0 content, should then be
$\re\delta\tau\im B(h)+\im\delta\tau\re B(h)$
with $B(h)=\sum_Rq^2b_q(h)-\sum_Lq^2b_q(h)$ and
$b_q(h)=\partial_\tau[\ln F_q(h;\tau)-\ln F_q(0;\tau)]$. A fit of this form
to $\mathcal{C}(h)$ at eight torons, with the complex number $\delta\tau$ as
the only free parameter and $\varphi_0=0.08$, gives
\begin{center}
\begin{tabular}{cccccc}
\toprule
$k$&$N$&\multicolumn{2}{c}{$N^2\delta\tau$, fit}&$N^2\delta\tau$, Eq.~\eqref{eq:dtau}&residual\\
\midrule
$(1,0)$&12&$+0.001$&$+0.124\,\rmi$&$+0.126\,\rmi$&$0.03$\\
$(1,0)$&16&$0.000$&$+0.125\,\rmi$&$+0.126\,\rmi$&$0.01$\\
$(0,1)$&12&$+0.002$&$-0.122\,\rmi$&$-0.126\,\rmi$&$0.03$\\
$(1,1)$&12&$-0.257$&$-0.005\,\rmi$&$-0.253$&$0.02$\\
$(1,1)$&16&$-0.255$&$-0.003\,\rmi$&$-0.253$&$0.01$\\
$(1,1)$&24&$-0.253$&$-0.001\,\rmi$&$-0.253$&$0.001$\\
$(1,-1)$&12&$+0.259$&$+0.005\,\rmi$&$+0.253$&$0.02$\\
$(2,0)$&12&$-0.008$&$+0.464\,\rmi$&$+0.505\,\rmi$&$0.07$\\
$(2,1)$&12&$-0.540$&$+0.306\,\rmi$&$-0.505+0.379\,\rmi$&$0.02$\\
\bottomrule
\end{tabular}
\end{center}
where the last column is the norm of the residual relative to that of
$\mathcal{C}$
(four torons at $N=24$). The same fit without the factors $q^2$ leaves
residuals of $0.10$ to $0.24$, and a fit to a shift of the toron
$0.7$ to $0.8$. The fitted $\delta\tau$ is proportional to $\varphi_0^2$ at
small amplitude ($N^2\re\delta\tau=-0.0629$, $-0.257$, and
$-1.12$ for $\varphi_0=0.04$, $0.08$, and $0.16$ at $N=12$, to be compared
with $-0.0632$, $-0.253$, and $-1.01$) and does not depend on the masses
[$-0.253$ for $(m,M)=(-\frac12,\frac32)$ and $(-\frac32,\frac12)$, $-0.249$
for $(-\frac12,\frac12)$]. Without the curvature term it approaches the same
value more slowly ($-0.186$, $-0.213$, and $-0.232$ at $N=8$, $12$, and $16$). For the
strong field of Sect.~\ref{sec:nonflat}, Eq.~\eqref{eq:dtau} and the toron
term give $-15.2\,N^{-2}$, and the values in the table there extrapolate
linearly in $N^{-2}$ to $-15.1$.

Equation~\eqref{eq:dtau} describes the modulus as well. The cross term in
$\ln A_a$ for the overlap operator, which was noted in
Sect.~\ref{sec:modnonflat}, is predicted to be
$\re\{\delta\tau\sum q^2\partial_\tau[\ln F_q(h;\tau)-\ln F_q(0;\tau)]\}$
with the sum over all Weyl fermions. Fits on $24^2$ lattices give
$N^2\delta\tau=-0.005+0.129\,\rmi$ and $-0.246-0.003\,\rmi$ for $k=(1,0)$ and
$(1,1)$ with the Wilson kernel, and $-0.239-0.003\,\rmi$ for $k=(1,1)$ with
the kernel $\gamma_5\vsub{D}{W}(2+\vsub{D}{W})^{-1}$ at $m_0=-1/2$. On $12\times24$
and $16\times32$ lattices ($t=2$), $k=(1,0)$ gives
$N_1^2\im\delta\tau=0.250$ and $0.251$, against the predicted
$0.253$, and $k=(0,1)$ gives $-0.067$ against $-0.063$, which confirms the
factor $\tau_2$ in Eq.~\eqref{eq:dtau}.

For the zeros we take a background whose wave vectors add up to zero at third
order,
$\omega=\varphi_0[\cos(2\pi x_1/L+0.4)+0.8\cos(2\pi x_2/L+1.3)+0.6\sin(2\pi(x_1+x_2)/L+2.1)]$,
for which
$\langle\bar{\mathcal{A}}^3\rangle L^3=(164.5-164.5\,\rmi)\varphi_0^3$.
Equation~\eqref{eq:dhpred} then predicts
$N^2(\delta h_1+\rmi\delta h_2)=(8.73-8.73\,\rmi)q^2\varphi_0^3$. For
$\varphi_0=0.1$ and $q=1$ the zero of $\det K_m$ is found at
$N^2(\delta h_1+\rmi\delta h_2)=(8.6-8.6\,\rmi)\times10^{-3}$ for $N=8$ and
$(8.7-8.7\,\rmi)\times10^{-3}$ for $N=12$ and $16$; the zero of the overlap
operator with the Wilson kernel is at $(8.5-8.5\,\rmi)\times10^{-3}$ for
$N=8$ and $(8.7-8.7\,\rmi)\times10^{-3}$ for $N=12$ and $16$; for $q=2$ we find $(3.46-3.47\,\rmi)\times10^{-2}$ and
$(3.49-3.49\,\rmi)\times10^{-2}$ at $N=8$ and $12$, four times as much; and
the displacement is proportional to $\varphi_0^3$ (ratios of $8.0$ between
$\varphi_0=0.05$, $0.1$, and $0.2$). For the background of
Sect.~\ref{sec:zeros}, $\langle\bar{\mathcal{A}}^3\rangle=0$, which is why
the displacement there is of higher order, $a^4\varphi_0^5$.

\begin{figure}[t]
\centering
\includegraphics[width=0.98\textwidth]{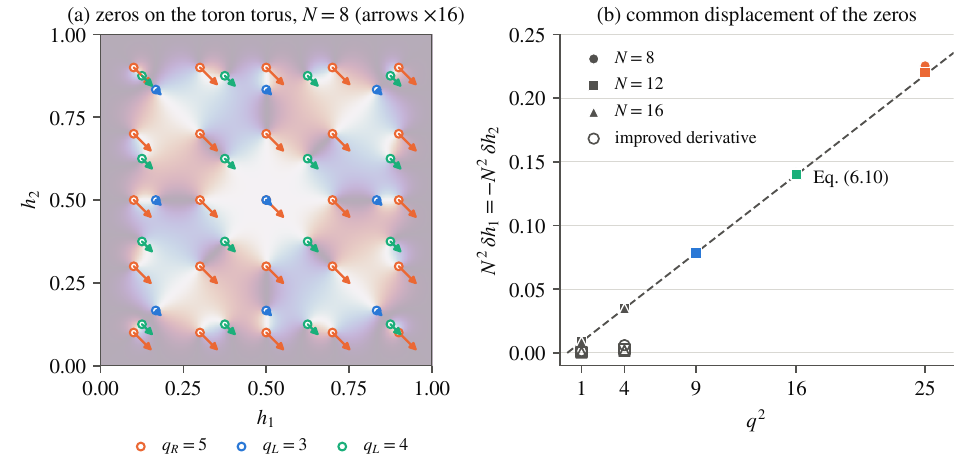}
\caption{Zeros of the lattice determinants of the 3-4-5-0 model on a
non-flat background with $Q=0$ [the background of Eq.~\eqref{eq:dhpred} with
$\varphi_0=0.1$; overlap operator, Wilson kernel, $s=(0,0)$]. (a)~Phase of
$\Wref=\PhiB^{[s]}$ in the toron torus (shaded), its vortices (circles), and
the displacement of the corresponding lattice zeros at $N=8$, magnified by a
factor of $16$ (arrows); the zeros of the flavors of charge $5$ and $3$ that
cancel at $(\frac12,\frac12)$ separate. (b)~Common displacement of the zeros
of a flavor versus $q^2$ for $N=8$, $12$, and $16$, including test charges $q=1$
and $2$ (gray); the dashed line is Eq.~\eqref{eq:dhpred}. Open symbols:
improved lattice derivative (Appendix~\ref{app:a2}), for which the
displacement vanishes at order $a^2$.}
\label{fig:zeros}
\end{figure}

Figure~\ref{fig:zeros} shows the consequence for the 3-4-5-0 model on the same
background with $\varphi_0=0.1$. The determinant of the flavor of charge $q$
vanishes at $q^2$ points, which are the vortices of $\Phiref$, of winding
$+1$ for the right-mover and $-1$ for the left-movers. On the lattice all
$25+9+16$ zeros of the three flavors are displaced, and those of one flavor
by one and the same vector, to $10^{-14}$, as Eq.~\eqref{eq:dhpred} requires:
at $N=8$ we find $N^2(\delta h_1+\rmi\delta h_2)=0.225-0.223\,\rmi$,
$0.078-0.078\,\rmi$, and $0.141-0.140\,\rmi$ for $q=5$, $3$, and $4$, against
$0.218$, $0.079$, and $0.140$ times $1-\rmi$, and at $N=12$
$0.220-0.220\,\rmi$, $0.0785-0.0785\,\rmi$, and $0.140-0.140\,\rmi$.
Near $h=(\frac12,\frac12)$ the effect is qualitative. There a zero of the
right-mover of charge $5$ and a zero of a left-mover of charge $3$ coincide in
the continuum, the windings cancel, and $\Phiref=\PhiB^{[s]}$ has no vortex.
On the lattice the two zeros separate, so that the lattice weight acquires a
vortex-antivortex pair, whereas the hybrid weight has two zeros without
winding, next to a bosonic phase that is regular. Elsewhere each displaced
zero is accompanied by a vortex of $\PhiB^{[s]}$ at the undisplaced position,
as in Proposition~\ref{prop:obs}.

Three conclusions follow. First, on smooth backgrounds the leading artifacts
of the lattice fermion weight, in modulus and in phase, are given by
Eqs.~\eqref{eq:dtau} and \eqref{eq:dhpred}, derived in the low-momentum
expansion of Appendix~\ref{app:a2} and confirmed numerically for three
lattice operators. They are not local counterterms: $\delta\tau$ and the shift of the
toron are averages of the gauge potential over the torus, which are nonlocal
functionals of $F_{12}$. They vanish as $a^2$ at fixed physical field, and they are absent at this
order for a lattice derivative without the term $\bar\Pi^3$ in
Eq.~\eqref{eq:Dlow} (Appendix~\ref{app:a2}); we verified this for the
overlap operator, and for the operator \eqref{eq:bf} it is a prediction. Second, by this argument the weight
\eqref{eq:Zlat} is consistent to this order: its modulus and its phase are those of one and the
same function, the continuum weight with the modified parameters. Third, in
the hybrid weight only the modulus is modified. Besides the discontinuity of
Proposition~\ref{prop:obs}, whose size is given by Eq.~\eqref{eq:dhpred} and
is in general of order $a^2$, the hybrid weight therefore combines the modulus
of the toron function at $\tau+q^2\delta\tau$ with the phase of the toron
function at $\tau$.

\subsection{Rough gauge fields}
\label{sec:roughnum}
On smooth backgrounds the artifacts of the lattice $\eta$ phase are thus under
control. The gauge fields of a lattice ensemble are not smooth, and there the
bosonic phase is the only exact reference: by Proposition~\ref{prop:interp}
it is the phase of continuum fermions on the interpolated field for every
$U\in\mathcal{D}_0$.

\textit{Ensemble.} We take plaquette angles $F_{12}(n)$ that are independent
Gaussian variables of variance $1/\beta$, projected on $\sum_nF_{12}(n)=0$,
and torons $h$ that are uniformly distributed. Up to terms of order
$\rme^{-\pi^2\beta/2}$ this is the $Q=0$ sector of the two-dimensional $U(1)$
gauge theory with the Villain action at $\beta=1/(ea)^2$. The ensemble
contains no fermion determinant: it probes the lattice phase on typical
fields of the pure gauge theory, not the convergence of expectation values in
the chiral gauge theory. The bulk field is
$U_i(x,t)=\exp[\rmi qf(t)A_i(x)]$ with the lift
$A_\mu=2\pi h_\mu/N_\mu+\epsilon_{\mu\nu}\Delta^*_\nu\omega$ of
Eq.~\eqref{eq:lathodge}, the same for all flavors. This is the extension most
favorable to the lattice phase, since it supplies the information that $U^q$
alone does not carry (Sect.~\ref{sec:rough}). We measure
\begin{equation}
 d\equiv\arg\bigl(\Phi_\eta/\PhiB^{[s]}\bigr),\qquad
 \PhiB^{[s]}=\Phiref\bigl(h(U);s\bigr),
\label{eq:ddef}
\end{equation}
normalized at the trivial field, with $s=(0,0)$, for the 3-4-5-0 model and,
in order to vary the largest charge, for the 5-12-13-0 model with
$(q_R,q_L)=(13,5)$ and $(0,12)$.

\begin{table}[t]
\centering
\caption{Median of $|d|$ and root-mean-square value of $d$, where
$d=\arg(\Phi_\eta/\PhiB^{[s]})$ is the deviation of the lattice $\eta$ phase from
the exact bosonic phase, on Gaussian ensembles of $Q=0$ gauge fields on
$N\times N$ lattices, and number $\vsub{n}{idx}$ of configurations in which the
Hermitian Wilson operator of at least one flavor has a nonzero index. Each
entry is from $16$ configurations ($10$ for $N=16$).}
\label{tab:rough}
\small
\setlength{\tabcolsep}{4pt}
\begin{tabular}{rrcccccc}
\toprule
\multicolumn{8}{c}{3-4-5-0 model, $q_{\max}=5$}\\
\midrule
&&\multicolumn{2}{c}{$N=12$}&\multicolumn{2}{c}{$N=16$}&\multicolumn{2}{c}{$\vsub{n}{idx}$}\\
\cmidrule(lr){3-4}\cmidrule(lr){5-6}\cmidrule(lr){7-8}
$\beta$&$\beta/q_{\max}^2$&median&rms&median&rms&$N=12$&$N=16$\\
\midrule
640&25.6&$1.1\times10^{-3}$&$1.2\times10^{-3}$&$7.2\times10^{-4}$&$1.4\times10^{-3}$&0&0\\
320&12.8&$2.6\times10^{-3}$&$2.9\times10^{-3}$&$1.5\times10^{-3}$&$3.0\times10^{-3}$&0&0\\
160&6.4&$6.9\times10^{-3}$&$7.1\times10^{-3}$&$3.7\times10^{-3}$&$6.8\times10^{-3}$&0&0\\
80&3.2&$1.5\times10^{-2}$&$1.9\times10^{-2}$&$1.2\times10^{-2}$&$1.8\times10^{-2}$&0&0\\
40&1.6&$4.4\times10^{-2}$&$5.8\times10^{-2}$&$3.2\times10^{-2}$&$6.4\times10^{-2}$&1&1\\
20&0.8&$0.14$&$0.38$&$0.11$&$0.49$&9&6\\
10&0.4&$1.1$&$1.6$&$0.88$&$1.2$&9&8\\
\midrule
\multicolumn{8}{c}{5-12-13-0 model, $q_{\max}=13$, $N=12$}\\
\midrule
$\beta$&$\beta/q_{\max}^2$&median&rms&&&$\vsub{n}{idx}$&\\
\midrule
5120&30.3&$9.6\times10^{-4}$&$1.2\times10^{-3}$&&&0&\\
2560&15.1&$2.1\times10^{-3}$&$5.4\times10^{-3}$&&&0&\\
1280&7.6&$1.7\times10^{-3}$&$5.4\times10^{-3}$&&&0&\\
640&3.8&$1.1\times10^{-2}$&$2.5\times10^{-2}$&&&0&\\
320&1.9&$3.5\times10^{-2}$&$4.5\times10^{-2}$&&&0&\\
160&0.95&$4.0\times10^{-2}$&$0.20$&&&7&\\
80&0.47&$0.24$&$0.72$&&&12&\\
\bottomrule
\end{tabular}
\end{table}

\begin{figure}[t]
\centering
\includegraphics[width=0.62\textwidth]{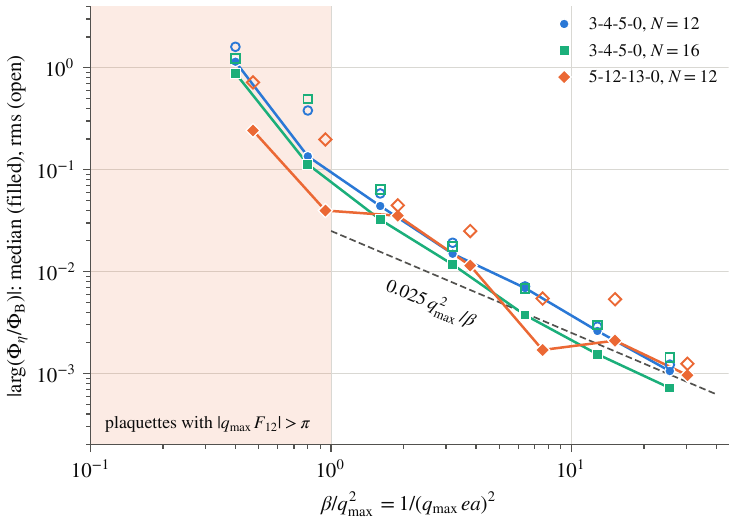}
\caption{Median (filled symbols) and root-mean-square value (open symbols)
of the deviation of the lattice $\eta$ phase from the exact bosonic phase on
Gaussian ensembles of $Q=0$ gauge fields with plaquette variance $1/\beta$
(Table~\ref{tab:rough}), as a function of $\beta/q_{\max}^2=1/(q_{\max}ea)^2$. The dashed line is Eq.~\eqref{eq:rmsd} for the part induced by the
transverse field; the toron-only part is below $5\times10^{-4}$ here.
In the shaded region plaquettes with $|q_{\max}F_{12}|>\pi$ occur on these
lattices [Eq.~\eqref{eq:betac}]. The bosonic phase is exact for all $\beta$
shown.}
\label{fig:rough}
\end{figure}

The results are given in Table~\ref{tab:rough} and Fig.~\ref{fig:rough}.
Three regimes can be distinguished.

\textit{(i) $\beta/q_{\max}^2\gtrsim3$.} The deviation is small. It has two
parts, $d=\vsub{d}{t}+\vsub{d}{c}$ mod~$2\pi$, where $\vsub{d}{t}=\arg[\Phi_\eta(h,0)/\PhiB^{[s]}]$
is the artifact of the toron alone (Sect.~\ref{sec:etaphase}) and
$\vsub{d}{c}=\arg[\Phi_\eta(h,\omega)/\Phi_\eta(h,0)]$ the part induced by the
transverse field; $\PhiB^{[s]}$ is the same for the two backgrounds. At fixed
$N$ and $\beta\to\infty$, $d$ tends to $\vsub{d}{t}$, whose median is
$(2$--$5)\times10^{-4}$ on the $12^2$ lattice and $2\times10^{-4}$ on the $16^2$
lattice. In the range shown it is a small part of $d$. For
$\beta/q_{\max}^2\gtrsim10$ the median of the field-induced part scales as
\begin{equation}
 \median|\vsub{d}{c}|\simeq0.025\,\frac{q_{\max}^2}{\beta}
 =0.025\,(q_{\max}ea)^2,
\label{eq:rmsd}
\end{equation}
with coefficients between $0.014$ and $0.036$ for all ensembles in this
range, including those at fixed physical volume described below; for
$3\lesssim\beta/q_{\max}^2\lesssim10$ the deviation differs from
Eq.~\eqref{eq:rmsd} by up to a factor of two. It depends on $N$ at fixed
$\beta$ and, as a function of $\beta/q_{\max}^2$, on the model no more than
the scatter between these small samples. The coefficient is thus an empirical
one for these ensembles. The distribution of $d$ is broad: its largest values
come from torons close to a vortex of $\Phiref$, near which the phase does
not converge uniformly [notion~(c) of Sect.~\ref{sec:zeros}]. The
root-mean-square deviation is therefore larger,
$(0.03$--$0.09)\,q_{\max}^2/\beta$, and fluctuates between independent
ensembles.

The local model of Sect.~\ref{sec:zeros} accounts for this. Near a vortex of
$\Phiref$ at $h_*$ the lattice phase has its vortex at a displaced point, and
with a complex coordinate $z$ centered at $h_*$ (for $t=1$,
$z=\delta h_1\pm\rmi\,\delta h_2$) and the displacement $\delta$ one has
$d\simeq-\im(\delta/z)$ for $|z|\gg|\delta|$. For torons distributed
uniformly over the torus with $\rho$ such points per unit area, the probability
that $|d|>x$ is then $\pi\rho|\delta|^2/2x^2$ for $|\delta|/\ell\ll x\ll1$,
where $|\delta|^2$ is the mean of the squared displacements of these points
and $\ell\sim\rho^{-1/2}$ is the distance between vortices. This contribution
to the median is of order $|\delta|/\ell$, whereas its mean square,
$\pi\rho|\delta|^2\ln(\ell/|\delta|)$, carries a logarithm. The logarithm
arises from the range $|\delta|\ll|z|\ll\ell$, to which each logarithmic
interval of $|z|$ contributes equally; the disk $|z|\lesssim|\delta|$, where
$d$ is of order one, contributes only at order $|\delta|^2$. In a sample of
$n$ torons the largest deviation is of order $|\delta|(\pi\rho n/2)^{1/2}$, as
long as this is small compared with one ($|d|\le\pi$), and the sample
root-mean-square value is dominated by a few torons and converges slowly
with $n$. The same tail arises where zeros of two flavors with opposite
windings coincide in the continuum, as at $h=(\frac12,\frac12)$ for the
charges $5$ and $3$: the lattice separates them into a vortex-antivortex
pair (Fig.~\ref{fig:zeros}), and $d\simeq-\im[(\delta_5-\delta_3)/z]$
with the displacements $\delta_5$ and $\delta_3$ of the two zeros. For the
3-4-5-0 model $\rho$ therefore counts the $48$ vortices of $\Phiref$ and this
point. If $\delta$ were of
order $a^2$ at fixed physical volume, as on smooth backgrounds
(Sect.~\ref{sec:origin}), the root-mean-square deviation would carry an
extra factor $[\ln(L/a)]^{1/2}$ relative to the median. Our samples are too
small to test this, and we have not separated the two contributions: for
individual configurations the dependence of $d$ on $\beta$ at fixed $N$
varies between about $\beta^{-1}$, as for a term of second order in the
field, and $\beta^{-3/2}$, as for a displacement of third order. The median is
the appropriate measure of the typical deviation for a structural reason, not
only a statistical one.

At fixed physical volume, $eL=N/\sqrt\beta$, Eq.~\eqref{eq:rmsd} implies that
the deviation decreases as $a^2$. We checked this directly with independent
ensembles of $16$ configurations ($12$ for $N=24$). For $eL=1$ we find
$N^2\median|\vsub{d}{c}|=0.61$, $0.40$, $0.35$, and $0.61$ at $N=12$,
$16$, $20$, and $24$, and for $eL=1.5$ we find $1.3$, $2.7$, and $1.2$ at
$N=12$, $16$, and $20$, against $0.025\,(q_{\max}eL)^2=0.63$ and $1.4$; the
toron-only part is also of order $a^2$, with
$N^2\median|\vsub{d}{t}|=0.03$--$0.06$. The root-mean-square deviation
follows the same trend with a larger scatter. Its largest value,
$N^2\langle d^2\rangle^{1/2}=16$ at $eL=1.5$ and $N=16$, comes from a single
configuration with $|d|=0.24$, whose toron lies at a distance $0.003$ from a
vortex. The lattice $\eta$ phase thus converges on the ensemble, with an
artifact of second order in the field. As on the smooth backgrounds of
Sect.~\ref{sec:nonflat}, this artifact is a cross term between the toron and
the field: at $h=0$ the terms of second order cancel between the flavors by
Eq.~\eqref{eq:charges}, and we find $d\propto\beta^{-2}$ there.
Equation~\eqref{eq:dtau} does not describe the artifact quantitatively,
however, because for a field with a white spectrum the modes with $ak\sim1$
contribute as much as those to which the low-momentum expansion applies. The
dependence on the bulk extension is of the size of the artifact itself: for
$N=12$ the root-mean-square difference between ramps of three and of six
layers is $8\times10^{-4}$ at $\beta=320$ and $9\times10^{-4}$ at $\beta=80$,
and it decreases for longer ramps ($1\times10^{-4}$ and $3\times10^{-4}$
between $12$ and six layers). Without the curvature term $R_a$ the deviation
is larger by factors of $3.5$ and $1.5$, respectively.

\textit{(ii) $1\lesssim\beta/q_{\max}^2\lesssim3$.} The deviation grows faster
than Eq.~\eqref{eq:rmsd}, to a median of $0.03$--$0.04$ and a root-mean-square
value of $0.06$ at $\beta/q_{\max}^2=1.6$ in the 3-4-5-0 model, as the largest plaquette angles of the links of charge $q_{\max}$
approach $\pi$ and the gap of the corresponding Wilson operator narrows.

\textit{(iii) $\beta/q_{\max}^2\lesssim1$.} The deviation rises to order one: its
root-mean-square value is $0.2$--$0.5$ near $\beta/q_{\max}^2=1$ and $0.7$--$1.6$
near $\beta/q_{\max}^2=0.4$. This
is where plaquettes with $|q_{\max}F_{12}|>\pi$ appear on these lattices: by
Eq.~\eqref{eq:betac} their expected number for $q_{\max}=5$ and $N=12$ is
$0.01$, $0.7$, and $7$ at $\beta=40$, $20$, and $10$. In this regime the
Hermitian Wilson operator of one or more flavors acquires a nonzero index
(Table~\ref{tab:rough}), and the lattice phase depends strongly on the bulk
extension: at $\beta=20$ the root-mean-square difference between ramps of
three and of six layers is $0.20$, with a maximum of $0.48$ among six
configurations. The onset moves with the largest charge as
Eq.~\eqref{eq:betac} predicts, from $\beta\approx20$--$40$ for $q_{\max}=5$ to
$\beta\approx160$--$320$ for $q_{\max}=13$. The modulus of lattice fermions
fails at the same point. When the Hermitian Wilson operator of a flavor has a
nonzero index, the overlap operator with the kernel
$\gamma_5\vsub{D}{W}(2+\vsub{D}{W})^{-1}$ at $m_0=-1/2$ has exact zero modes, and
$A_a$ vanishes although $\PhiB^{[s]}$ is regular. On the $12^2$ lattice this
happens, at $h$ or at $h=0$, in $1$, $9$, and $10$ of the $16$ configurations
at $\beta=40$, $20$, and $10$, and in none for $\beta\ge80$. On the remaining
configurations the root-mean-square deviation of $\ln[A_a(h)/A_a(0)]$ from
the continuum toron function, with $A_a(0)$ the modulus in the same
transverse field at $h=0$, is $0.03$--$0.04$ for $\beta\ge80$, where the
toron artifact of Sect.~\ref{sec:etamod} dominates, $0.07$ at $\beta=40$,
$0.4$ at $\beta=20$, and $1.0$ at $\beta=10$.

\textit{$\bbZ_q$ strings.} The configurations of Proposition~\ref{prop:string}
isolate the mechanism. On a $12\times12$ lattice with the toron
$h=(0.13,0.21)$ we rotate a stack of $\ell=N/2$ links by an angle $\theta$
between $0$ and $2\pi/5$; at $\theta=2\pi/5$ the links of charge $5$ are those
of the toron itself, while $h_1$ has changed by $1/10$. For
$\theta\le0.3\times2\pi/5$, where $|5F_{12}|\le0.6\,\pi$ at the two end
plaquettes, $|d|\le3\times10^{-4}$, the same for ramps of $3$, $6$, $12$, and
$24$ layers. At $\theta=0.5\times2\pi/5$, where $|5F_{12}|=\pi$, the gap of
the Hermitian Wilson operator of charge $5$ has closed to $0.01$ and
$d=(4$--$7)\times10^{-3}$. At $\theta=2\pi/5$,
\begin{equation}
 \text{$d=1.79$, $1.37$, $1.12$, and $1.00$ for ramps of $3$, $6$, $12$, and $24$ layers:}
\label{eq:dstring}
\end{equation}
the phase of the lattice partition function is determined by the bulk field
and not by the boundary field. The bosonic phase is
$\Phiref(h+\theta\,\hat1/4\pi;s)$ throughout, by Theorem~\ref{thm:phase}.

In summary, with the most favorable bulk extension the lattice $\eta$ phase
of Ref.~\cite{Yonekura:2026sec} is typically accurate to $0.025\,(q_{\max}ea)^2$
on ensemble fields for $(q_{\max}ea)^2\lesssim0.1$, degrades for
$(q_{\max}ea)^2\gtrsim0.3$, and, on these lattices, is not determined by the
two-dimensional field for $(q_{\max}ea)^2\gtrsim1$; this threshold moves
logarithmically with the volume [Eq.~\eqref{eq:betac}]. The extension
through the common lift supplies the information that the links $U^q$ lack,
but only through bulk plaquettes of charge $q$ that pass through $-1$
(Sect.~\ref{sec:rough}). The bosonic phase is exact in all three regimes.

\section{Conclusions and outlook}
\label{sec:concl}
In this paper, we examined the bosonized lattice theory as the source of the
phase of a chiral fermion weight for the 3-4-5-0 model in the $Q=0$ sector,
and separated what it fixes at finite lattice spacing from what it leaves to
the continuum limit (Table~\ref{tab:status}).

\textit{Fixed at finite lattice spacing.} First, phase equivalence (A) holds
exactly, at finite lattice spacing and without counterterms, provided that
(i)~the spin structure is supplied by the quadratic-refinement sign
\eqref{eq:arf} for each flavor, (ii)~the boson sits at the free-fermion
radius, and (iii)~the boson is in the Villain form (Theorem~\ref{thm:phase}).
The conditions (i) and (ii) are necessary; (i) exactly, and (ii) on the
numerical evidence of Sect.~\ref{sec:Rdep}. Without (i), the phase is
that of a different, spin-summed theory, and the difference is topological
(Fig.~\ref{fig:phase}). Without (ii), the vortices of the two phases
separate; since the radius is exactly marginal, the continuum limit does not
bring them together. The condition (iii) makes (ii) exact; in the Villain
form the radius is not renormalized, whereas with the admissibility condition
it has to be tuned, and for the action \eqref{eq:SB} the renormalized radius
stays above the free-fermion value in the range that we examined
[Eq.~\eqref{eq:bound}]. Under these
conditions, the result holds for every gauge field with $Q=0$ and no
plaquette at $-1$, and the bosonic phase is nothing but the phase of
continuum Weyl fermions on the interpolated lattice field
(Proposition~\ref{prop:interp}).

\textit{Left to the continuum limit.} Then, local completion (B) fails at
finite lattice spacing in readings (B1) and (B2), whereas our numerical
results on the backgrounds that we examined are consistent with reading (B3).
With a Ginsparg--Wilson or boundary-fermion modulus, $\Delta\Gamma_a$
consists of a volume term, a universal nonlocal remainder of order $a^2$, and
logarithmic dipole singularities at the displaced zeros
[Eq.~\eqref{eq:dipole}]; by Proposition~\ref{prop:obs}, the discontinuity of
the hybrid weight at the vortices of $\PhiB$ cannot be removed by any
continuous counterterm. On the smooth backgrounds that we examined, the
hybrid weight and the fermionic weight differ by effects that decrease with
the lattice spacing, as $a^2$ away from the zeros and with a displacement of
the zeros that is in general of order $a^2$ [Eq.~\eqref{eq:dhpred}]. By
Eq.~\eqref{eq:supnorm}, the hybrid weight converges to the continuum weight
at the same rate to the extent that the modulus does, whereas the phase of a
fermionic weight does not converge uniformly near its displaced zeros. This
is evidence for, but not a proof of, the convergence of expectation values;
the fermionic modulus has not been controlled over rough gauge fields,
uniformly or in the $L^1$ sense, and beyond the bound \eqref{eq:admq} it can
vanish where the bosonic phase is regular. The exact bosonized phase is,
therefore, not by itself a regularization. What is exact is the bosonic
partition function $\ZB$ as a whole, with modulus and phase from the same
functional integral.

\textit{The lattice $\eta$ phase.} Measured against the exact phase, the
phase of the lattice partition function of Ref.~\cite{Yonekura:2026sec}
converges as $a^2$ without counterterms on flat and on smooth non-flat
backgrounds, away from the zeros of the determinant, with artifacts that are
known in closed form [Eqs.~\eqref{eq:etaerr}, \eqref{eq:dtau}, and
\eqref{eq:dhpred}]. For the overlap operator, we verified that an improved
lattice derivative removes them at order $a^2$; for the boundary-fermion
operator, this is a prediction. On Gaussian ensembles of rough gauge fields,
the median of the deviation of the phase induced by the transverse field is
about $0.025\,(q_{\max}ea)^2$ [Eq.~\eqref{eq:rmsd}] and vanishes as $a^2$ at fixed physical volume;
however, the phase comes to depend on the extension to three dimensions when plaquette angles of the links of
charge $q_{\max}$ exceed $\pi$. Note that the two kinds of finite-spacing
effects are of different nature. The modular shift and the displacement of
zeros come from one term of the lattice Weyl operator and are removed by
Symanzik improvement. On the other hand, the loss of information in the map
$U\mapsto U^q$ (Proposition~\ref{prop:string}) is not repaired by any
improvement of the lattice derivative of an operator that sees only $U^q$; it
can be avoided only with information from the fundamental links, and in the
extension that uses it, the problem reappears as bulk plaquettes at $-1$.

\textit{What the bosonic phase offers.} In the Abelian $Q=0$ sector, the
bosonic phase is nothing but the continuum toron function evaluated on the
toron of the lattice field [Eq.~\eqref{eq:hybclosed}], and in the continuum
limit of the two-dimensional theory, the lattice $\eta$ phase converges to
the same function. The gain is thus not in the limit but before it:
exactness at finite lattice spacing, independence of any extension to three
dimensions, and validity for $(ea)^2\lesssim1$ instead of
$(q_{\max}ea)^2\ll1$. The hybrid weight does not realize this gain, because
its modulus is fermionic. Where bosonization is exact, the bosonic lattice
theory itself is the consistent choice, and no hybrid is needed; a hybrid can
be of use only where a phase is carried over from one formulation to another,
and there the coincidence of zeros and vortices is the criterion that
Proposition~\ref{prop:obs} provides. More generally, our analysis singles out
the notion of a local lattice theory whose partition function has, at finite
lattice spacing, the phase of continuum fermions on the interpolated gauge
field. For two-dimensional $U(1)$ theories, the Villain boson with the Arf
sign is such a theory. A motivation for this notion comes from the
renormalization group (RG). An exact RG (blocking) transformation from the
continuum to the lattice is designed to preserve the partition function in a
given background gauge field, so that a lattice action on such an RG
trajectory would reproduce, at finite lattice spacing, the phase of the
continuum fermions on the interpolated field, as in the original derivation
of the Ginsparg--Wilson relation~\cite{Ginsparg:1981bj}. Such an action is,
however, fermionic in general, and its locality is not guaranteed.
Bosonization provides a special case in which a local action with this
property is known explicitly, as in the present model. Note that a hybrid
prescription requires, in addition, that the zeros of its modulus coincide
with the vortices of such a phase (Proposition~\ref{prop:obs}).
Whether a local lattice theory of this kind exists where no bosonization is
available is not clear so far; the decisive tests lie there, and this is a future
problem. We hope that the present results, when further developed, will be
useful to set up such tests.

It is interesting to extend the present analysis in the following
directions:
\begin{itemize}
\item \textit{$Q\neq0$.} In Eq.~\eqref{eq:SB} the zero mode of $\phi_\alpha$
couples to $q_{V,\alpha}\sum_nN_{12}=q_{V,\alpha}Q$, and the Bianchi identity
requires the total magnetic charge $-2q_{A,\alpha}Q$~\cite{Morikawa:2024zyd}.
The partition function vanishes unless operators with scalar charge
$q_{V,\alpha}Q$ and magnetic charge $-2q_{A,\alpha}Q$ are inserted, that is,
$|q_{R,\alpha}Q|+|q_{L,\alpha}Q|$ fermions per flavor, $12$ in total for
$Q=\pm1$. The comparison must then be made for amplitudes with insertions,
with the magnetic operators realized in the Villain form through the dual
scalar~\cite{Berkowitz:2023pnz} rather than through excised
regions~\cite{Abe:2023uan}, in view of Sect.~\ref{sec:stiff}. The matching of
zero loci [Eq.~\eqref{eq:dipole}] becomes the matching of the dependence on
the insertion points.
\item \textit{Rough gauge fields.} The ensembles of Sect.~\ref{sec:roughnum}
are Gaussian, on lattices up to $16^2$ ($24^2$ at fixed physical volume),
and their fields were extended to
three dimensions with the common lift. Ensembles generated with a compact
gauge action, larger lattices, bulk extensions that use only the links
$U^q$ seen by each flavor, and a lattice derivative improved to order $a^4$,
for which the artifacts of Eqs.~\eqref{eq:dtau} and \eqref{eq:dhpred} are
absent on smooth backgrounds, are natural next steps. The bosonic side is
given in closed form by Eq.~\eqref{eq:thm2}.
\item \textit{Four dimensions.} No bosonization is available, but an
independent reference for the phase exists for special backgrounds. For
gauge fields that are independent of one coordinate, with a commuting
constant component $h$ along it, the phase of an anomaly-free chiral
determinant reduces to a convergent sum over the spectrum of a
three-dimensional Dirac operator~\cite{Misumi:2026aps}. The local
Chern--Simons terms cancel, and what survives is a function of the holonomy
$h$ that is of fifth order in the fields. This is the four-dimensional
counterpart of the toron function of Sect.~\ref{sec:ref}: as there, the phase
that remains after anomaly cancellation is of spectral rather than local
origin. Reference~\cite{Misumi:2026aps} compares it with the continuum $\eta$
invariant on a five-dimensional cylinder; the same benchmark can be applied
to the lattice $\eta$ phase of Sect.~\ref{sec:eta}.
\item \textit{Non-Abelian theories.} For gauged Wess--Zumino--Witten
models~\cite{Onoda:2026nab} the phase is no longer a function of finitely
many holonomies and the boson is not Gaussian. The fine-tuning problem of
Sect.~\ref{sec:stiff} is absent there, because the free-fermion fixed point is
isolated and attractive; this does not by itself show that a given
admissible lattice action flows to it, and what must be controlled is the
crossover length. In the terms of Table~\ref{tab:status}, the counterpart of
the radius then moves from the first group to the second. This
suggests using the 3-4-5-0 model itself as the first non-Abelian test.
Summed over spin structures, $N_f$ Dirac fermions are the $Spin(2N_f)_1$
Wess--Zumino--Witten model, so that two Dirac fermions correspond to
$Spin(4)_1=SU(2)_1\times SU(2)_1$, with a field that takes values in
$Spin(4)=SU(2)\times SU(2)$. The gauge group is embedded in the Cartan tori
of $Spin(4)_L$ and $Spin(4)_R$ with charges $(3,4)$ and $(5,0)$ on the vector
representation, for which the condition
$\Tr(t_Lt_L)=\Tr(t_Rt_R)$ of Ref.~\cite{Onoda:2026nab} reads
$9+16=25$. In this formulation all radii, including those of the Abelian
factors, are protected by $Spin(4)_L\times Spin(4)_R$, which the gauging
breaks only through the super-renormalizable gauge coupling; the spin
structure is fixed by gauging, with the Arf invariant, the single $\bbZ_2$
that is the kernel of $Spin(4)\to SO(4)$, rather than one $\bbZ_2$ per
flavor; and Eqs.~\eqref{eq:Wref} and \eqref{eq:Zalpha} provide the exact
reference for the toron phase. The same model in the Villain form of
Sect.~\ref{sec:lat} is exactly solvable, so that the non-Abelian lattice
construction can be calibrated on a problem whose answer is known. One
global point needs care. A rotation by $2\pi$ in the gauge group lifts in
$Spin(4)$ to $(-1)^{q_1+q_2}$, which is $-1$ for both $(3,4)$ and $(5,0)$, so
that the gauge group embeds homomorphically not into $Spin(4)_L$ or
$Spin(4)_R$ separately but into $[Spin(4)_L\times Spin(4)_R]/\bbZ_2$, with
the diagonal $\bbZ_2$ of the centers, which acts trivially on the
Wess--Zumino--Witten field. How this structure combines with the
fermionization through the Arf invariant is a future problem.
Because the Wess--Zumino term is imaginary, the comparison
cannot rely on straightforward importance sampling. The coincidence of zeros
and vortices should be examined there as well.
\end{itemize}

\section*{Acknowledgements}
This work was partially supported by Japan Society for the Promotion of Science (JSPS) Grant-in-Aid for Scientific Research Grant Numbers JP25K17402 (O.M.) and JP25KJ1954 (S.O.).
O.M.\ acknowledges the RIKEN Special Postdoctoral Researcher Program and RIKEN FY2025 Incentive Research Projects.

The numerical code and parts of the manuscript were prepared with the assistance of the AI system Claude (Anthropic), including its coding agent Claude Code; the authors checked all results and take full responsibility for the content.

\appendix
\section{Poisson resummation}
\label{app:poisson}
Let $(q_V,q_A)$ be the charges of one flavor and consider
\begin{align}
 \Theta^{[s]}(h)&=\sum_{w\in\bbZ^2}(-1)^{(w_1+s_1)(w_2+s_2)}\rme^{-E(w)},
\notag\\
 E(w)&=\pi R^2\Bigl[t(w_1+2q_Ah_1)^2+\frac{(w_2+2q_Ah_2)^2}{t}\Bigr]
 +2\pi\rmi q_V(h_1w_2-h_2w_1).
\end{align}
Poisson resummation over $w_2$, with dual variable $k\in\bbZ$, gives
\begin{align}
 \Theta^{[s]}(h)&=\sqrt{\frac{t}{R^2}}\,\rme^{4\pi\rmi q_Aq_Vh_1h_2}
 \sum_{w_1,k\in\bbZ}(-1)^{(w_1+s_1)s_2}
 \exp\bigl\{2\pi\rmi h_2(q_Vw_1+2q_A\varkappa)\bigr\}
\notag\\
 &\qquad{}\times
 \exp\Bigl\{-\pi t\Bigl[R^2(w_1+2q_Ah_1)^2
 +\frac{(\varkappa+q_Vh_1)^2}{R^2}\Bigr]\Bigr\},
 \qquad\varkappa\equiv k-\tfrac12(w_1+s_1).
\label{eq:poisson}
\end{align}
At $R^2=1/2$, with $n_R\equiv\varkappa+w_1/2$ and
$n_L\equiv w_1/2-\varkappa$, both in $\bbZ+s_1/2$ and otherwise
unconstrained, the exponent becomes
$-\pi t[(n_R+q_Rh_1)^2+(n_L-q_Lh_1)^2]+2\pi\rmi h_2(q_Rn_R+q_Ln_L)$ and the
sign becomes $(-1)^{s_1s_2}\rme^{\rmi\pi s_2(n_R+n_L)}$. The double sum
factorizes into $F_{q_R}(h)\overline{F_{q_L}(h)}$, which is
Eq.~\eqref{eq:Thetas}. Without the sign, $\varkappa=k$ and the pair $(n_R,n_L)$ runs over the
two sectors $n_{R,L}\in\bbZ$ and $n_{R,L}\in\bbZ+\frac12$ subject to
$n_R-n_L\in2\bbZ$; writing the projection as a sum over $s'$ yields
Eq.~\eqref{eq:spinsum}. Equivalently,
$\sum_s(-1)^{(w_1+s_1)(w_2+s_2)}=2$. For $R^2\neq1/2$ the quadratic form in
Eq.~\eqref{eq:poisson} is not the sum of squares of $n_R+q_Rh_1$ and
$n_L-q_Lh_1$ and no factorization occurs.

\section{Proof of Proposition~\ref{prop:dec}}
\label{app:proof}
For 1-cochains $a,b$ and a 0-cochain $f$ define
$(a\cup b)(n)=a_1(n)b_2(n+\hat1)-a_2(n)b_1(n+\hat2)$,
$(\rmd a)(n)=\Delta_1a_2(n)-\Delta_2a_1(n)$, and $(\rmd f)_\mu=\Delta_\mu f$.
The Leibniz rule gives
\begin{equation}
 \sum_n(\rmd f\cup b)(n)=-\sum_nf(n)(\rmd b)(n),\qquad
 \sum_n(a\cup\rmd f)(n)=\sum_n(\rmd a)(n)f(n+\hat1+\hat2).
\label{eq:leibniz}
\end{equation}
The second term of Eq.~\eqref{eq:SB} is
$(\rmi q_V/2\pi)\sum_n(A\cup D\phi)(n)$. Insert
$A=H+\rmd\chi+C$ and $D\phi=H'+\rmd\sigma+2q_AC$ with constant
$H_\mu=2\pi h_\mu/N_\mu$, $H'_\mu=2\pi v_\mu/N_\mu$, and
$C_\mu=\epsilon_{\mu\nu}\Delta_\nu^*\omega$. By Eq.~\eqref{eq:leibniz},
$\rmd H=\rmd H'=\rmd\rmd\sigma=0$, $\rmd C=F_{12}$, and $\sum_nC_\mu(n)=0$, the
nine terms reduce to
\begin{equation}
 \sum_nA\cup D\phi=(2\pi)^2(h_1v_2-h_2v_1)-2q_A(\chi,F_{12})
 +\sum_nF_{12}(n)\sigma(n+\hat1+\hat2)+2q_A\sum_nC\cup C,
\end{equation}
and $h_1v_2-h_2v_1=h_1w_2-h_2w_1$. In Fourier space
$\sum_nC_1(n)C_2(n+\hat1)$ and $\sum_nC_2(n)C_1(n+\hat2)$ are both equal to
$N_1N_2\sum_p(\rme^{\rmi p_1}-1)(\rme^{\rmi p_2}-1)|\tilde\omega(p)|^2$, so that
$\sum_nC\cup C=0$. The first term of Eq.~\eqref{eq:SB} follows from the
orthogonality of exact, coexact, and harmonic cochains and
$\sum_{n,\mu}C_\mu(n)^2=(F_{12},GF_{12})$. This proves Eq.~\eqref{eq:dec} for
a real lift with $N_{12}=0$.

For the original variables, let $A'=A+2\pi m$ with an integer 1-cochain $m$,
so that $N_{12}'=-\rmd m$ and $\ell'=\ell-2q_Am$, while $D\phi$ is unchanged.
The second and third terms of Eq.~\eqref{eq:SB} change by
$\rmi q_V[\sum_nm\cup D\phi-\sum_n(\rmd m)(n)\phi(n+\hat1+\hat2)]
=\rmi q_V[2q_A\sum_nm\cup A+2\pi\sum_nm\cup\ell]$, where
Eq.~\eqref{eq:leibniz} was used. The last term is in $2\pi\rmi\bbZ$ and the
first cancels in the sum over flavors when $\sum_\alpha q_{V,\alpha}q_{A,\alpha}=0$.
A lift with $N_{12}=0$ exists if and only if $\sum_nN_{12}=Q=0$. \qed

\section{Artifacts of order $a^2$ on smooth backgrounds}
\label{app:a2}
We collect the argument behind Eqs.~\eqref{eq:Dlow}--\eqref{eq:dhpred}. It
concerns the low-momentum form of the Weyl block of a lattice operator; modes
at the cutoff contribute local functionals of the gauge field, which on a
$Q=0$ background do not depend on the toron and cannot produce the toron-field
cross terms considered here.

\textit{Classification.} Under the lattice rotation by $\pi/2$,
$\Pi\to\rmi\Pi$, $\bar\Pi\to-\rmi\bar\Pi$, and $F_{12}$ is invariant, so that
the spin of an operator is defined modulo $4$. The Weyl block of the
operator has spin $1$. At order $a$ it would have to be an operator of
dimension $2$ and spin $1$ mod $4$; there is none, since $\Pi^2$, $\Pi\bar\Pi$,
$\bar\Pi^2$, and $F_{12}$ have spin $2$, $0$, $-2$, and $0$. (The Wilson term,
of spin $0$, mixes the two chiralities and enters the Weyl block only at order
$a^2$, through operators of spin $1$.) At order $a^2$ the operators of
dimension $3$ and spin $1$ mod $4$ are $\bar\Pi^3$, of spin $-3$, the products
of two $\Pi$ and one $\bar\Pi$ in any order, and $F_{12}\Pi$, $\Pi F_{12}$.
Hence
\begin{equation}
 D=\Pi+a^2\bigl[c_3\bar\Pi^3+\mathcal{P}(\Pi,\Pi,\bar\Pi)
 +c_FF_{12}\Pi+c_F'\Pi F_{12}\bigr]+O(a^3),
\label{eq:Dclass}
\end{equation}
where $\mathcal{P}$ is a linear combination of the three orderings. Only
$c_3$ is sensitive to the breaking of the continuous rotation symmetry to
its $\bbZ_4$ subgroup. For a lattice derivative
$\nabla_\mu=(\rmi/a)\,g(a\Pi_\mu)$ with $g(x)=x-\gamma x^3+O(x^5)$, the Weyl
block $\sum_\mu\sigma_\mu\nabla_\mu$ restricted to one chirality contains
$-\gamma a^2(\Pi_1^3+\rmi\Pi_2^3)$, and
$\Pi_1^3+\rmi\Pi_2^3=\frac14\bar\Pi^3+(\text{terms of type $\mathcal{P}$})
+(\text{commutators})$, the commutators being proportional to $F_{12}$ and
its derivatives. Thus $c_3=-\gamma/4$, which is $-1/24$ for the centered
difference, $g(x)=\sin x$, and $0$ for the improved difference
$g(x)=\frac43\sin x-\frac16\sin2x=x+O(x^5)$. The Wilson term, the kernel of
the overlap operator, and the curvature term $R_a$ are of spin $0$ or
proportional to $F_{12}$; their anisotropic parts, such as
$\Pi_1^4+\Pi_2^4$ in the Laplacian, come with at least one further power of
$a$ and enter the Weyl block at order $a^3$ or higher. They contribute to
$\mathcal{P}$ and $c_F$, $c_F'$ but not to $c_3$.

\textit{Toron-field cross terms.} On a background with $Q=0$ the conjugation of
Eq.~\eqref{eq:Dsim} maps $\Pi\to\Pi^{(h)}$,
$\bar\Pi\to\bar\Pi^{(h)}+2q\bar{\mathcal{A}}$, and leaves $F_{12}$
invariant, and to first order in $a^2$
\begin{equation}
 \delta\ln\det D=a^2\Tr\bigl\{[\Pi^{(h)}]^{-1}X\bigr\},
\label{eq:firstorder}
\end{equation}
where $X$ is the bracket of Eq.~\eqref{eq:Dclass} after conjugation; second
order is $O(a^4)$. On a torus, $\Pi^{(h)}$ and $\bar\Pi^{(h)}$ are diagonal
in momentum space, with eigenvalues $\pi(p)$ and $\bar\pi(p)$, whereas
$\bar{\mathcal{A}}$ and $F_{12}$ have no constant mode. A trace of a product
of diagonal operators and of factors $\bar{\mathcal{A}}(k_i)$ or $F_{12}(k_i)$
requires $\sum_ik_i=0$. Consequently:
\begin{itemize}
\item The terms of type $\mathcal{P}$ are at most linear in
$\bar{\mathcal{A}}$ and do not contribute beyond the toron-only artifact.
\item The terms $F_{12}\Pi$ and $\Pi F_{12}$ give $\Tr F_{12}=0$;
after conjugation no term of the form $\bar{\mathcal{A}}F_{12}$ arises from
them.
\item The term $c_3\bar\Pi^3$ gives, at second order in $\bar{\mathcal{A}}$,
$4q^2c_3\sum_k\bar{\mathcal{A}}(k)\bar{\mathcal{A}}(-k)\sum_p
[3\bar\pi(p)-\bar k]/\pi(p)$, where the term with $\bar k$ comes from the
ordering $\bar{\mathcal{A}}\bar\Pi\bar{\mathcal{A}}$; it is odd under
$k\to-k$ and cancels in the sum. What remains is
$12q^2c_3\langle\bar{\mathcal{A}}^2\rangle\,
\Tr\{[\Pi^{(h)}]^{-1}\bar\Pi^{(h)}\}$, the response to a change of
the complex structure. At third order it gives
$8q^3c_3\langle\bar{\mathcal{A}}^3\rangle\Tr\{[\Pi^{(h)}]^{-1}\}$,
the response to a constant complex shift of $\Pi^{(h)}$, i.e.\ of the toron.
\end{itemize}
With $c_3=-1/24$ these are the two terms of Sect.~\ref{sec:origin}. Both are
exact consequences of Eq.~\eqref{eq:firstorder} away from the zeros of the
determinant; the only approximation is the low-momentum form
\eqref{eq:Dclass} itself.

\textit{Zeros.} At a zero $\Pi^{(h)}$ has no inverse, and the displacement
\eqref{eq:dhpred} follows instead from first-order perturbation theory for the
zero mode. Let $h_*$ be a zero of the continuum determinant of a fermion of
charge $q$. Then $\Pi^{(h_*)}$ has a one-dimensional kernel, spanned by a plane
wave $|0\rangle$ whose momentum cancels the toron; since $\Pi^{(h)}$ is normal,
$|0\rangle$ is a left and right eigenvector, with eigenvalue
$\pi_0(h)=(2\pi q/L_1)(\delta h_1+\rmi\delta h_2/t)$, $\delta h=h-h_*$, and
$\Pi^{(h_*)}|0\rangle=\bar\Pi^{(h_*)}|0\rangle=0$,
$\langle0|\Pi^{(h_*)}=\langle0|\bar\Pi^{(h_*)}=0$. All other eigenvalues are of
order $1/L$. To first order in $a^2$ the eigenvalue that vanishes at $h_*$
becomes $\pi_0(h)+a^2\langle0|X|0\rangle$, so that the zero moves to the point
where $\pi_0(h_*+\delta h)=-a^2\langle0|X|0\rangle$. Every monomial of $X$ that
has $\Pi^{(h_*)}$ or $\bar\Pi^{(h_*)}$ at either end drops out. This removes
all terms of type $\mathcal{P}$, each of which contains two factors
$\Pi^{(h)}$ among three, and the terms $F_{12}\Pi$ and $\Pi F_{12}$. Of
$c_3(\bar\Pi^{(h)}+2q\bar{\mathcal{A}})^3$ there remain
$8q^3c_3\langle\bar{\mathcal{A}}^3\rangle$ and
$4q^2c_3\langle0|\bar{\mathcal{A}}\bar\Pi^{(h_*)}\bar{\mathcal{A}}|0\rangle
=4q^2c_3\sum_k\bar{\mathcal{A}}(-k)\bar k\,\bar{\mathcal{A}}(k)$, which vanishes
because it is odd under $k\to-k$. Hence
$\pi_0(h_*+\delta h)=-8a^2q^3c_3\langle\bar{\mathcal{A}}^3\rangle$, which is
Eq.~\eqref{eq:dhpred} for $c_3=-1/24$; the other chirality gives the complex
conjugate equation, that is, the same displacement. The term of second order
in the field, which changes the complex structure, does not move the zeros,
in accordance with the fact that the zeros of $F_q(h;\tau)$ do not depend
on~$\tau$.

\textit{Test with an improved derivative.} For the improved difference
$c_3=0$, and Eqs.~\eqref{eq:dtau} and \eqref{eq:dhpred} predict that both
effects vanish at order $a^2$. We replaced the centered difference in the
Wilson Dirac kernel of the overlap operator ($r=1$, $m_0=-1$) by the improved
one, which requires links over two lattice spacings and leaves the Wilson
term unchanged. On the background of Sect.~\ref{sec:origin}, $\varphi_0=0.1$,
the zero of the charge-one determinant is displaced by
\begin{center}
\begin{tabular}{cccc}
\toprule
$N$&8&12&16\\
\midrule
$N^2\,\delta h_1$, centered difference&$0.00852$&$0.00869$&$0.00872$\\
$N^2\,\delta h_1$, improved difference&$0.00152$&$0.00075$&$0.00043$\\
\bottomrule
\end{tabular}
\end{center}
with $\delta h_2=-\delta h_1$ in all cases. The centered difference
approaches the prediction $0.00873$ of Eq.~\eqref{eq:dhpred}; for the
improved difference $N^2\delta h$ decreases as $N^{-2}$, i.e.\ the
displacement is of order $a^4$. For charge two the values are $0.0343$,
$0.0348$, $0.0349$ and $0.0061$, $0.0030$, $0.0017$.

The cross term of the overlap modulus between the toron and a plane wave
($\varphi_0=0.08$, eight torons; Sect.~\ref{sec:origin}) behaves in the same
way. Its root-mean-square value is
\begin{center}
\begin{tabular}{ccccc}
\toprule
$N$&8&12&16&24\\
\midrule
$k=(1,1)$, centered&$1.9\times10^{-2}$&$5.9\times10^{-3}$&$3.4\times10^{-3}$&$1.3\times10^{-3}$\\
$k=(1,1)$, improved&$5.4\times10^{-3}$&$5.1\times10^{-4}$&$1.7\times10^{-4}$&$3.1\times10^{-5}$\\
$k=(1,0)$, centered&$1.7\times10^{-2}$&$7.5\times10^{-3}$&$4.1\times10^{-3}$&$1.8\times10^{-3}$\\
$k=(1,0)$, improved&$7.7\times10^{-3}$&$5.7\times10^{-4}$&$9.7\times10^{-5}$&$2.1\times10^{-5}$\\
\bottomrule
\end{tabular}
\end{center}
With the centered difference it decreases as $N^{-2}$ and the fitted
$N^2\delta\tau$ approaches the prediction ($-0.243$ and $+0.127\,\rmi$ at
$N=24$, against $-0.253$ and $+0.126\,\rmi$); with the improved difference it
decreases roughly as $N^{-4}$, and the fitted $N^2\delta\tau$ is
$-0.006$ and $+0.001\,\rmi$ at $N=24$. Finally, on torons the deviation of the
overlap modulus from the continuum,
$N^2\max_{h\in\mathcal{H}}|\Delta\Gamma_a(h)-\Delta\Gamma_a(0)|$, which is
$6.9$, $7.0$, $6.9$, $6.8$, and $6.8$ at $N=8$, $12$, $16$, $24$, and $32$ for the centered
difference (Table~\ref{tab:mod}), becomes $2.2$, $0.33$, $0.053$,
$1\times10^{-3}$, and $1\times10^{-4}$ for the improved one. The toron
artifact of Sect.~\ref{sec:mod}, too, is therefore due to the term
$\bar\Pi^3$, as the expansion of $\ln\mathsf{s}^2$ given there suggests; the
invariant terms of type $\mathcal{P}$ do not contribute on torons at this
order.

\section{Numerical details}
\label{app:num}
All identities above were checked numerically: Eqs.~\eqref{eq:Fq},
\eqref{eq:spinsum}, and \eqref{eq:Thetas} for random $h$, $t$, $s$, and
charges (agreement to $10^{-13}$); the periodicity of
$\prod_\alpha Z_\alpha$ and the anomalous phases of a single flavor; the
exact gauge invariance of Eq.~\eqref{eq:SB} for the charges \eqref{eq:3450}
under small, large, and non-smooth gauge transformations, including those
that generate $N_{12}\neq0$ (the imaginary part changes by an integer
multiple of $2\pi$); and Eq.~\eqref{eq:dec} on random configurations
(agreement to $10^{-13}$).

The stiffness was measured in the sector $w=0$ with the lifted field
$\varsigma$, using a checkerboard heat bath with truncated Gaussian
conditional distributions for $x\ge0.5$ and four-hit Metropolis updates with
uniform proposals in the allowed interval otherwise, $1$--$2\times10^5$
sweeps per point, and the estimator
$\kappa=2\pi N^2/[\hat p^2\langle|\tilde\varsigma(p)|^2\rangle]$ at
$p=(2\pi/N,0)$ and $(0,2\pi/N)$; the momenta $(1,1)$ and $(2,0)$ in units of
$2\pi/N$ give compatible values. Errors are from a binning analysis. The
estimator returns $8.00(15)$ for the free Gaussian model with $x=8$ and
$3.30(3)$ for the uniformly weighted square-ice height model.

Overlap operators on non-flat backgrounds were constructed from the singular
value decomposition of the Wilson operator with $m_0=-1$. The boundary-fermion
determinants of Sect.~\ref{sec:eta} used $m=-M=-1$ and flat regions of $14$
layers on each side of a ramp of nine layers (smooth, $n=37$) or three layers
(sharp, $n=31$); with eight flat layers the coefficient in
Eq.~\eqref{eq:etaerr} fluctuates between $0.066$ and $0.071$. The doubled
lattice has $2n$ layers and periodic boundary conditions in $t$; antiperiodic
ones give the same result to machine precision.

On non-flat backgrounds (Sect.~\ref{sec:nonflat}) the operator $K_m$ is block
tridiagonal in $t$ with blocks of size $2N_1N_2$. Its determinant was
computed by an LU decomposition with partial pivoting that proceeds layer by
layer, the rows left over after the elimination of one layer being coupled
to the next two. The plain block recursion
$S_t=A_t-C_tS_{t-1}^{-1}B_{t-1}$ should not be used: for $r=1$ the hopping
terms exceed the diagonal at small momenta, and rounding errors grow like
$2^t$. Zeros were located by Newton iteration on the complex determinant as
a function of $h$, to a precision of $10^{-12}$, with $n=38$ (flat regions of
$16$ layers and a ramp of six); the position of the zero changes by less than
$10^{-9}$ when the flat regions are extended to $24$ layers. The phases of
Sect.~\ref{sec:nonflat} used $n=37$ as in Table~\ref{tab:mod}, and the fits
of Sect.~\ref{sec:origin} $n=34$ (flat regions of $14$ layers and a ramp of
six) with eight torons drawn uniformly from $[0.05,0.95]^2$; for
$(m,M)=(-\frac12,\frac12)$ the flat regions had $22$ layers.

The ensembles of Sect.~\ref{sec:roughnum} used $n=34$ (flat regions of $14$
layers and a ramp of six) with $h$ uniform in $[0,1)^2$ for the 3-4-5-0
model, and $n=40$ (a ramp of $12$ layers) with $h$ uniform in
$[-\frac12,\frac12)^2$ for the 5-12-13-0 model, whose toron ramp would
otherwise be rough in the bulk. A control run of the 3-4-5-0 model with the
second setup agrees with the first within the statistical scatter, which is
up to a factor of two for single entries of Table~\ref{tab:rough}. In the
3-4-5-0 runs the same random numbers were used for all $\beta$ at a given
$N$, so that the configurations at different $\beta$ are rescaled copies of
one another, whereas the 5-12-13-0 configurations are independent. The ensembles at
fixed physical volume used the first setup, with independent configurations
for each $N$ and only the quantities shown in the text. The
potential $\omega$ was obtained from $F_{12}$ by a Fourier transform, and the
dependence on the bulk extension and on $R_a$ was measured on six
configurations for each $\beta$. The index in Table~\ref{tab:rough} is half
the spectral asymmetry of $\gamma_5\vsub{D}{W}$ with $r=1$ and $m_0=-1/2$ for the
links $U^q$. On $8^2$ lattices the ramp of the toron of the charge-five flavor
is itself rough in the bulk (up to $0.65$ per layer), and the artifact of the
toron alone, $8\times10^{-3}$, dominates; these data are not used.

\bibliographystyle{utphys}
\bibliography{ref}
\end{document}